\documentclass[trackchanges,twocolumn]{aastex701}

\usepackage{mathptmx}
\usepackage[T1]{fontenc}
\usepackage{ae,aecompl}
\usepackage{graphicx}   
\usepackage{amsmath}    
\usepackage{amssymb}    
\usepackage{verbatim} 
\usepackage[english]{babel}
\usepackage[dvipsnames]{xcolor}
\usepackage{natbib}
\usepackage{txfonts}
\usepackage{pifont}
\usepackage{longtable} 
\usepackage{booktabs} 

\newcommand{\teff}{$T_{\rm eff}$}
\newcommand{\logg}{$\log g$}
\newcommand{\vsini}{$v\sin i$}
\newcommand{\kms}{km\,s$^{-1}$}

\begin{document}

\title{Photometric Survey of Variable Stars in the Open Clusters NGC\,2506 and NGC\,6709}

\author[orcid=0000-0001-8657-1573,sname='Joshi']{Yogesh C. Joshi}
\affiliation{Aryabhatta Research Institute of Observational Sciences (ARIES), Manora Peak, Nainital - 263001, India}
\email[show]{yogesh@aries.res.in}  

\author[gname=Rittik Ram , sname='Bhattacharjee']{Rittik Ram Bhattacharjee} 
\affiliation{Department of Physics, Tezpur University, Napaam - 784028, India}
\email{smartrittik@gmail.com}

\author[orcid=0000-0001-5119-8983, gname=Jayanand ,sname=Maurya]{Jayanand Maurya}
\affiliation{Xinjiang Astronomical Observatory, Chinese Academy of Sciences, No. 150, Science 1 Street, Urumqi, Xinjiang 830011, P. R. China}
\email{maurya.jayanand@gmail.com}

\author[0000-0002-4638-1035, gname=Prasanta K., sname='Nayak']{Prasanta K. Nayak}
\affiliation{Indian Institute of Science Education and Research (IISER), Pune, Maharashtra - 411008, India}
\affiliation{Aryabhatta Research Institute of Observational Sciences (ARIES), Manora Peak, Nainital - 263001, India}
\email{nayakphy@gmail.com}
\author[sname=Saraswat ,gname=Aaditri]{Aaditri Saraswat}
\affiliation{Department of Physics \& Astrophysics, University of Delhi, Delhi - 110007, India}
\email{aadi.saraswat835@gmail.com}

\author[orcid=0000-0001-7134-2874, gname=Yu ,sname=Zhang]{Yu Zhang}
\affiliation{Xinjiang Astronomical Observatory, Chinese Academy of Sciences, No. 150, Science 1 Street, Urumqi, Xinjiang 830011, P. R. China}
\affiliation{School of Astronomy and Space Science, University of Chinese Academy of Sciences, Beijing 100049, People’s Republic of China}
\email{zhy@xao.ac.cn}

\begin{abstract}
We present a long-term photometric and astrometric study of the open clusters NGC\,2506 and NGC\,6709 to identify variable stars in the cluster fields. Time-series CCD photometric data in the $R$ band were analyzed to construct differential light curves for 2102 stars in NGC\,2506 and 4441 stars in NGC\,6709. NGC\,2506 was monitored on 30 nights over a baseline of approximately 1028 days, while NGC\,6709 was monitored on 12 nights over 584 days. Cluster membership was determined from \textit{Gaia} DR3 astrometry using a parametric mixture model. Periodic variability was detected using Lomb-Scargle periodograms, yielding 64 variable stars in the field of NGC\,2506 and 78 in the field of NGC\,6709. Periods are reported for the first time for 40 variables in NGC\,2506 and 69 variables in NGC\,6709. The recovered periods span approximately 0.06 to 11.1 days for NGC\,2506 and 0.07 to 11.6 days for NGC\,6709. Among the 64 variables in NGC\,2506, 48 are classified as cluster members, while 8 are cluster members among the 78 variables in NGC\,6709. A single random-forest classifier trained on external survey labels, using nine features and predicting nine variability classes, provides physical types to these variable stars. We further assess the classification using spectroscopically determined effective temperatures and locations on the H-R diagram, finding that the majority of the assigned variability types through the random-forest classifier are consistent with the expected temperature ranges and instability regions.
\end{abstract}

%
\section{Introduction}\label{intro}
Open clusters are gravitationally bound stellar systems formed from the same molecular cloud, typically containing a few hundred to several thousand stars \citep{2003ARA&A..41...57L}. They are primarily located within the Galactic disk and span a wide range of ages, from a few million to several billion years \citep{2022AA...660A...4H, 2023AJ....166..170J}. Due to their shared formation environment, member stars of an open cluster are considered to have nearly identical ages, chemical compositions, and distances from the observer. This near-uniformity makes open clusters as natural laboratories for testing stellar structure and evolution models, calibrating distance indicators, and probing the dynamical evolution of the Galactic disk \citep{ 2002NewA....7..553T, 2012MNRAS.421.1529G, 2013A&A...557A..10N, 2023JApA...44...71M}. Moreover, the presence of variable stars within open clusters helps to refine the stellar parameters, especially when studied in conjunction with accurate cluster membership data from astrometric missions like \textit{Gaia} complemented by spectroscopic data \citep{2019AA...623A..80C, 2020MNRAS.492.3602J}.

The study of variable stars in open clusters has provided valuable insights into both stellar evolution and the structure of the Milky Way \citep{2019AcA....69..321S, 2020ApJS..249...18C}. Pulsating variables, such as Cepheids, RR~Lyrae, and $\delta$ Scuti stars, provide direct probes to study stellar interiors through asteroseismology and have been useful in constraining the stellar evolution models such as convective overshooting, rotation, internal mixing, and radiative opacities, in a wide range of evolutionary stages \citep{2010aste.book.....A,2012MNRAS.419.2077M,2015A&A...580A..27M,2019ApJ...872L...9P, 2023MNRAS.526.1951D, 2025A&A...698A.304S,2025ApJ...989..123M}. Cepheids and RR Lyrae pulsating stars have also been used as a distance ladder due to their precise period-luminosity relations \citep{2011ApJ...738..185K, 2019ApJ...876...85R}. Rotational variables provide an effective tool for probing stellar magnetic activity, as starspots and plages associated with magnetic fields produce periodic brightness modulations \citep{2018MNRAS.473L..84A}. For cool main-sequence stars, magnetic activity decreases with age as angular momentum is lost through magnetized winds, leading to rotational spin-down. Consequently, rotational variables enable gyrochronological age estimates for cool main-sequence stars through the steady spin-down of magnetically active stars \citep{2009IAUS..258..345B, 2021A&A...645A.144M}. Eclipsing binaries in open clusters provide an independent tool to estimate physical parameters of the binary components such as the masses, radii, effective temperatures, and luminosities \citep{2020MNRAS.499..618J, 2020MNRAS.497.2899M}. Ellipsoidal variables and contact binaries probe tidally distorted close-binary configurations that are accessible to eclipsing-only techniques \citep{2025A&A...696A..16P}.

At ARIES, Nainital, we have initiated a long-term photometric survey of young and intermediate-age Galactic open clusters using 1-2 m class telescopes in India \citep{2012MNRAS.419.2379J, 2020MNRAS.499..618J, 2020MNRAS.492.3602J, 2023AJ....165...90M}. In this survey, we give higher priority to those clusters for which systematic variability studies have not been previously undertaken. The present study targets two such open clusters, NGC\,2506 and NGC\,6709, with complementary properties.

NGC\,2506 is a moderately rich, intermediate-age cluster located near the galactic anti-center direction in the constellation Monoceros, with an estimated age of 1.62 to 2.41\,Gyr, a heliocentric distance of approximately 3.1\,kpc, and a metallicity of $[\mathrm{Fe/H}] = -0.30$ to $-0.36$ \citep{1997MNRAS.291..763M, 2020MNRAS.499.1312K, Hunt_2023A&A...673A.114H, Perren_2023_Unified_cluster_catalog}. It occupies a critical evolutionary window between young open clusters and globular clusters \citep{2018AJ....155..138A, Rangwal_2019}. Its relatively high Galactic latitude ($b \approx +9.9^{\circ}$) limits both interstellar extinction and field star contamination \citep{2024A&A...686A.142L}, which otherwise hinder photometric studies of open clusters. Several previous studies investigated its photometric, kinematic, and spectroscopic properties, including studies of binaries and variable stars \citep{2007A&A...465..965A, 2020MNRAS.499.1312K, 2025MNRAS.544..271Y}. However, no comprehensive long-term study of the variable star population in this cluster has been carried out.

NGC\,6709 is a younger and relatively dense cluster in Aquila, at lower Galactic latitude ($b \approx +4.7^{\circ}$) and in a more crowded field. The cluster has a broad range of ages, from 65 to 320 Myr, as reported in the literature \citep{1999AJ....117..937S, 2020A&A...640A...1C, Hunt_2023A&A...673A.114H, Perren_2023_Unified_cluster_catalog, Li_2025_OC_parameters_mass_function}. It is located toward the center of the galaxy at a heliocentric distance in the range of 1.03 to 1.08 kpc \citep{2005A&A...438.1163K, 2020A&A...640A...1C, Hunt_2023A&A...673A.114H, Li_2025_OC_parameters_mass_function}. The metallicity of this cluster is not well constrained; however, spectroscopic observations of member stars from the Gaia-ESO survey using UVES indicate a near-solar metallicity of $Z = 0.013$ \citep{2021A&A...651A..84M}. The variable star population in this cluster has received very little attention in the past \citep{2021csss.confE.175C}.
 
Our aims in this work are threefold. First, to develop a reproducible, tunable pipeline capable of extracting high-quality differential light curves from multi-epoch CCD photometric data. Second, to examine this pipeline on NGC\,2506 as a validation benchmark against an existing literature catalogue of known variables given by \citet{2007A&A...465..965A}. Third, to construct a refined phase diagram that addresses aliasing, and night-to-night zero-point drifts, producing clean folded light curves that support subsequent variable star classification.

This paper is organized as follows. Section~\ref{sec:data} describes the observations and data acquisition. Section~\ref{sec:pipeline} presents the pipeline methodology of variable stars detection in detail. Section~\ref{sec:classification} presents the pipeline construction for the classification of the variable stars. Section~\ref{sec:members} discusses the membership estimation of the variable stars. Section~\ref{sec:cmd} describes the colour-magnitude diagrams and parameter estimation.  Section~\ref{spec_ana} outlines the spectroscopic analysis of the variable stars. We discuss our results in Section~\ref{sec:disc} before summarizing the present study in Section~\ref{sec:summ}.
\section{Data}\label{sec:data}
\subsection{Photometric Data}\label{sec:phot}
\subsubsection{NGC\,2506}\label{sec:ngc2506}
The NGC\,2506 observations were obtained with the 2k\,$\times$\,2k CCD mounted at the main port of the 1.3~m Devasthal Fast Optical Telescope (DFOT), which is primarily designed for high-speed photometry and time-domain astronomy \citep{2022JAI....1140004J}. It has a $2k\times2k$ CCD which can observe a field of view of about $18\times18$ arcmin$^2$. Based on a recent \textit{Gaia} DR3-based study, the radius containing 50\% of the total cluster members is $\sim$4 arcmin, while the tidal radius is $\sim$12.53 arcmin \citep{Hunt_2023A&A...673A.114H}, suggesting that the field of view of the detector contains the majority of the cluster population, extending close to the tidal radius. Data were collected on 30 nights between 15 February 2021 and 10 December 2023, yielding a total temporal baseline of approximately 1028 days. Each observing night produced multiple frames in the Johnson--Cousins $R$ band. In total, we acquired 10\,722 individual CCD frames, from which 2102 stars were detected across the observed field. The typical full width at half maximum of the point spread function varied between 1.86 and 3.45~arcseconds across the nights. The detailed observation log is given in Table~\ref{tab:obslog_ngc2506}.
\begin{table}
\centering
\caption{Observation log of the time-series data for the region of the cluster NGC\,2506.}
\label{tab:obslog_ngc2506}
\begin{tabular}{ccccc}
\hline
SN & Date & Start HJD & Duration & No. of \\
   & (YYYYMMDD) & (2400000+) & (hr) & Frames \\
\hline
1 & 20210215 & 59261.119619 & 1.79 & 375 \\
2 & 20210224 & 59270.091169 & 0.28 & 60 \\ 
3 & 20210226 & 59272.109909 & 5.11 & 1125 \\ 
4 & 20210228 & 59274.067038 & 6.59 & 1449 \\ 
5 & 20210304 & 59278.140777 & 1.17 & 10 \\ 
6 & 20210311 & 59285.233530 & 0.95 & 124 \\
7 & 20211116 & 59535.459745 & 1.09 & 209 \\
8 & 20211120 & 59539.449046 & 0.25 & 59 \\ 
9 & 20211121 & 59540.446542 & 1.43 & 322 \\
10 & 20211122 & 59540.506685 & 0.25 & 58 \\ 
11 & 20211218 & 59567.483455 & 0.52 & 118 \\
12 & 20211219 & 59567.505412 & 0.12 & 30 \\ 
13 & 20211220 & 59569.305772 & 1.67 & 353 \\
14 & 20220116 & 59596.242554 & 2.36 & 480 \\
15 & 20220117 & 59597.296051 & 0.78 & 179 \\
16 & 20220118 & 59598.156164 & 1.31 & 299 \\
17 & 20220201 & 59612.253602 & 1.57 & 360 \\
18 & 20220225 & 59636.196258 & 2.48 & 147 \\
19 & 20220319 & 59658.150277 & 0.42 & 60 \\ 
20 & 20220321 & 59660.090237 & 4.04 & 805 \\
21 & 20220328 & 59667.086160 & 3.72 & 525 \\
22 & 20220410 & 59680.095431 & 2.23 & 450 \\
23 & 20220416 & 59686.113530 & 2.04 & 455 \\
24 & 20220417 & 59687.105564 & 1.88 & 420 \\
25 & 20221213 & 59927.424870 & 2.31 & 525 \\
26 & 20230106 & 59951.416152 & 1.52 & 335 \\
27 & 20230108 & 59953.428208 & 1.42 & 310 \\
28 & 20230201 & 59977.340641 & 1.32 & 120 \\
29 & 20230206 & 59982.314666 & 1.29 & 261 \\
30 & 20231210 & 60289.329909 & 3.57 & 699 \\
\hline
\end{tabular}
\end{table}

\subsubsection{NGC\,6709}\label{sec:ngc6709}
The NGC\,6709 data were obtained using the same $2k\times2k$ CCD detector mounted on the 1.3-m DFOT. Based on a recent \textit{Gaia} DR3-based study, the radius containing 50\% of the total cluster members is $\sim$8.87 arcmin, while the tidal radius is $\sim$35.30  arcmin \citep{Hunt_2023A&A...673A.114H}, suggesting that the field of view of the DFOT detector covers primarily the central and denser regions of the cluster. The cluster was observed on 12 nights between 09 October 2021 and 16 May 2023, covering a temporal baseline of approximately 584 days. In total, we acquired 2993 individual CCD frames, from which 4441 stars were detected across the observed field. The full width at half maximum (FWHM) of the stellar profiles during the observations ranged from 1.75 to 3.87~arcseconds. A detailed observation log is given in Table~\ref{tab:obslog_ngc6709}.

Unlike the NGC\,2506 observing programme, which samples a long baseline, the NGC\,6709 observations sample the multi-epoch baseline with a smaller number of densely sampled nights, which provides a complementary cadence regime. The increased stellar crowding at the lower Galactic latitude of NGC\,6709, together with the high intra-night cadence, introduces distinct challenges for source matching and comparison star selection relative to NGC\,2506, and allows the common pipeline to be stress-tested on markedly different observational conditions with only a small number of field specific tuning parameters.
\begin{table}
\centering
\caption{Observation log of the time-series data for the region of the cluster NGC\,6709.}
\label{tab:obslog_ngc6709}
\begin{tabular}{ccccc}
\hline
SN & Date       & Start HJD & Duration & No. of \\
   & (YYYYMMDD) & (2400000+) & (hr) & Frames \\
\hline
1 & 20211009 & 59497.103609 & 1.66 & 240 \\
2 & 20211105 & 59524.070620 & 0.72 & 160 \\
3 & 20211106 & 59525.034231 & 1.10 & 246 \\
4 & 20211116 & 59535.038193 & 0.78 & 178 \\
5 & 20211117 & 59536.025016 & 1.06 & 237 \\
6 & 20211120 & 59539.023543 & 0.90 & 204 \\
7 & 20220319 & 59658.436858 & 1.57 & 360 \\
8 & 20220328 & 59667.452060 & 0.33 & 34 \\
9 & 20220410 & 59680.409004 & 1.64 & 280 \\
10 & 20220414 & 59684.401694 & 2.00 & 420 \\
11 & 20221031 & 59884.034294 & 0.77 & 180 \\
12 & 20230516 & 60081.269420 & 1.95 & 454 \\
\hline
\end{tabular}
\end{table}

\subsection{Spectroscopic data}
We utilized medium-resolution spectra of a total of 31 variable stars available in the Gaia-ESO archive, obtained under program IDs 072.D-0565, 075.D-0206, 114.27E6, and 193.B-0936. The sample comprises 21 variable stars in the NGC\,2506 region, including 19 cluster members (Section~\ref{sec:membership}), and 10 variable stars in the NGC\,6709 region, including three cluster members. The spectra were obtained with the GIRAFFE spectrograph mounted on the ESO Very Large Telescope. The spectroscopic data cover the wavelength ranges 396--457 nm (\(R\sim6300\)), 514--535 nm (\(R\sim29000\) and \(31750\)), 630--669 nm (\(R\sim17000\) and \(19200\)), and 880--954 nm (\(R\sim12000\)). These spectra were used to determine the radial velocity and atmospheric parameters of the variable stars.
\section{Detection of Variable Stars: Pipeline}\label{sec:pipeline}
\subsection{Pre-processing and Frame Alignment}
Raw CCD frames were bias-subtracted, flat-fielded, and astrometrically calibrated using standard IRAF-based routines \citep{1993ASPC...52..173T}. All science frames were aligned to a designated reference frame for each cluster. Because the per frame pixel coordinates of the same star drift across the different frames acquired on different observing nights due to pointing differences, image rotation, and atmospheric effects, a two-stage matching procedure is applied. A coarse affine transformation is first derived from a set of bright, isolated seed stars. A pixel-level refinement then minimizes the residual scatter using the matched stellar positions.
\subsection{KD-Tree Cross-Frame Source Matching}\label{sec:kdtree}
To identify the same star across frames taken at different epochs, we employ a $k$-dimensional tree (KD-Tree) nearest neighbour search \citep{2020NaMet..17..261V}. The KD-Tree organizes stellar positions in a binary space-partitioning data structure, enabling logarithmic time nearest neighbour lookup in two-dimensional pixel space. A match is accepted when the reciprocal nearest neighbour distance falls below a configurable tolerance of 1.2~pixels, with a tighter tolerance of 1.0~pixel applied at the master reference frame. Ambiguous matches, where multiple detections fall within the tolerance radius, are rejected to eliminate cross-identification errors before they enter the downstream differential photometry stage.
 
The output of this stage is a stable master catalogue of source identifiers. Each star carries a global star~ID that persists across all frames, independent of the local per frame detection IDs produced by the upstream photometry pipeline.
\subsection{Differential Photometry}\label{sec:diffphot}
Differential photometry is performed using two non-variable comparison stars per target source. For each target star, the differential magnitude at epoch $t$ is computed as
\begin{equation}
\Delta m(t) = m_{\rm target}(t) - m_{\rm comparison}(t).
\end{equation}
The accuracy of the differential photometry method is critical to the photometric constancy of the two comparison stars and to precise positional matching across all frames. For every target, candidate comparisons are drawn from stars inside a search radius of 350 pixels and within 1.5 mag of the target, so that the comparisons sample the same field region, airmass, and shot-noise regime; each candidate must additionally be measured in at least 50\% of all frames, with individual detections carrying photometric errors below 0.20 mag. Among the qualifying neighbours, the eight photometrically most stable are retained as the comparison pool. From this pool, the two comparison stars are chosen as the most consistent pair: the most stable star, $C$, and the pool star, $K$, whose frame-by-frame difference from $C$ has the smallest robust scatter. The pair is accepted only if the robust scatter of that mutual light curve satisfies $\sigma(C-K) \le 0.02$ mag, which certifies that both stars are genuinely non-variables over the time span of our observations. If no pair in the pool passes, the target is dropped from the candidate list rather than served by an unverified comparison. The star of the pair with the smaller scatter is then selected as the comparison star to calculate the differential magnitude of the target star. This comparison star is kept fixed for the corresponding target star throughout the observations. Observations lacking a valid measurement are excluded from the analysis. After differential photometry, three cleaning stages are applied sequentially.
\begin{enumerate}
\item A per night zero-point correction removes night-to-night photometric offsets that would otherwise contaminate the long baseline periodogram with low-frequency systematics. The correction is derived iteratively with $3\sigma$ clipping over up to 5 iterations, against the ensemble of comparison stars observed that night.
\item The time binning stage collapses frames taken within 0.0015~day ($\approx$ 2.2~minutes) of each other into weighted means, reducing short-cadence noise without compromising any signal at periods longer than about 5~minutes.
\item A series level robust sigma clip at $5\sigma$ (up to 4 iterations) removes individual points that lie well outside the running scatter.
\end{enumerate} 
\subsection{Lomb--Scargle Periodogram Analysis}\label{sec:period}
The core periodicity detection is carried out with the Lomb--Scargle periodogram, appropriate for unevenly sampled data \citep{1976Ap&SS..39..447L, 1982ApJ...263..835S}. For each trial frequency $f$, the Lomb--Scargle power is given by
\begin{equation}
P(f) = \frac{1}{2}\left[
\frac{\left(\sum_i y_i \cos 2\pi f (t_i-\tau)\right)^2}{\sum_i \cos^2 2\pi f (t_i-\tau)}
+\frac{\left(\sum_i y_i \sin 2\pi f (t_i-\tau)\right)^2}{\sum_i \sin^2 2\pi f (t_i-\tau)}
\right],
\end{equation}
where the time offset $\tau$ is defined by
\begin{equation}
\tan\!\left(4\pi f \tau\right)=
\frac{\sum_i \sin 4\pi f t_i}{\sum_i \cos 4\pi f t_i}.
\end{equation}

The frequency corresponding to the maximum power is adopted as the primary period hypothesis, and the top $N$ peaks (typically $N=5$--$10$) are preserved for downstream scoring and cluster refinement. Following standard practice in recent studies, the frequency grid is not fixed in length but is constructed adaptively using a samples per peak oversampling factor of $5$--$10$ times the nominal resolution $1/T$, where $T$ is the total observational baseline \citep{2018ApJS..236...16V}. The grid spans periods from $0.02$~d at the short end, covering the $\delta$ Scuti pulsators, up to a few tens of days, beyond which the sparse sampling does not support a reliable detection.
\subsection{Window Function and Aliasing}\label{sec:wfunction}
Ground-based photometry from a single observing site is inherently limited by the diurnal observing window and by the night-to-night gaps in the sampling. This window function imprints a characteristic spectral response on the periodogram, producing aliases at $f \pm k\,(1\,{\rm d}^{-1})$ for integer $k$. The one-day alias is particularly insidious for short-period pulsators such as $\delta$ Scuti and high-amplitude $\delta$ Scuti stars (HADS), where the true frequency and its diurnal alias can produce almost indistinguishable phase diagrams if no additional diagnostic is brought to bear. Our mitigation strategy follows four complementary steps. 
\begin{enumerate}
    \item The window function itself is computed and inspected for each star, and strong power at the one-day alias of the nominal peak is treated as a cautionary signal rather than as an independent detection.
    \item To assess the daily aliases and competing periodogram, we assessed the peak structure with its daily aliases and with $P/2$ and $2P$. Fits with two and three harmonics were also compared to assess sensitivity to the light-curve shape to find the optimum frequency.
    \item  A period refinement stage is run around the optimum frequency peak at finer grid spacing to pin down the true frequency within the peak width.
    \item We also examine the final phase diagram at a period of $2P$ to diagnose binarity, as true eclipsing binaries show two unequal minima when folded at $2P$, a signature absent in pulsators folded at their true period.
\end{enumerate}
%
\begin{figure*}
\centering
\includegraphics[width=1.0\textwidth, height=0.87\textwidth]{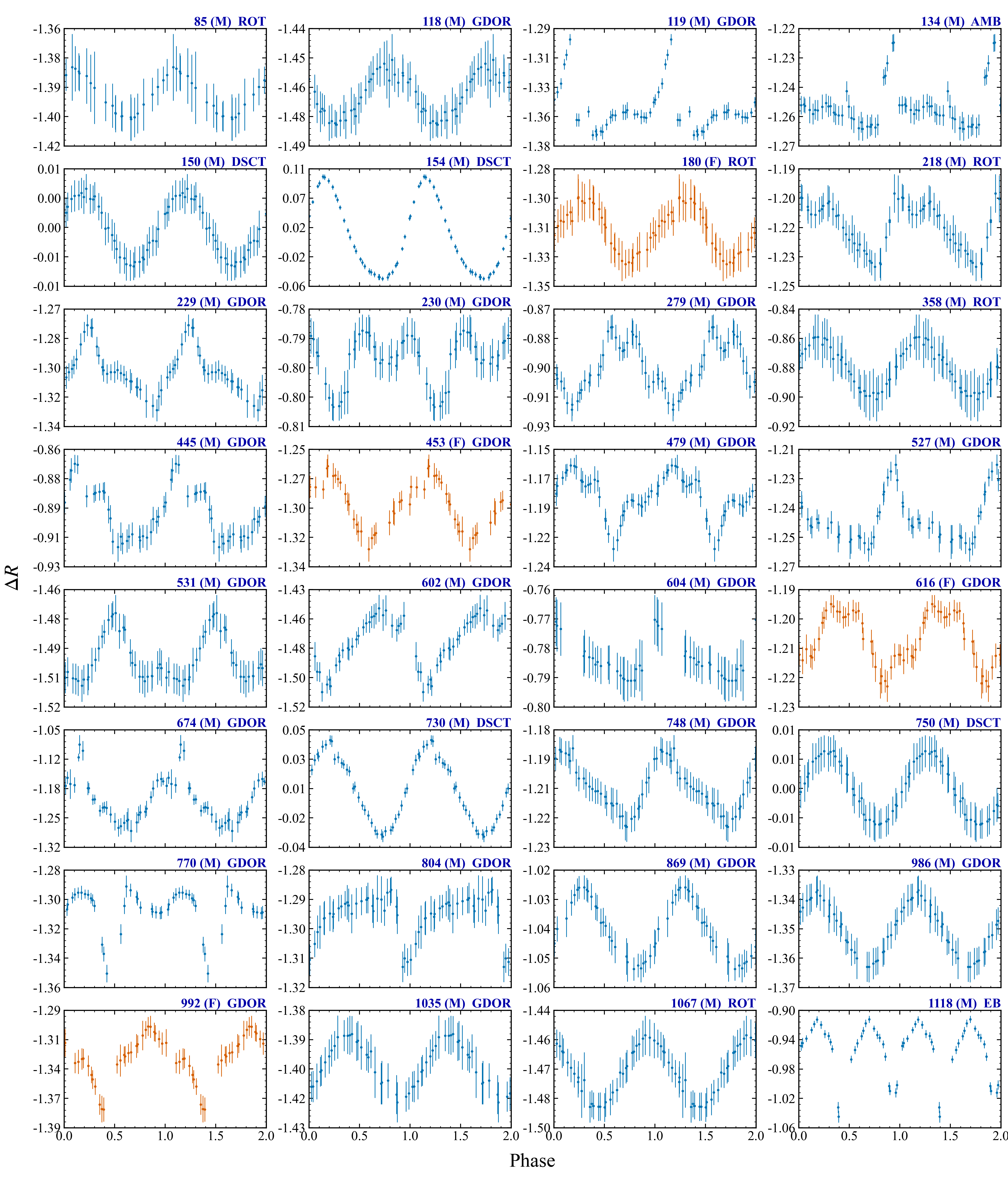}
\caption{Phase-folded $R$-band light curves of the 64 variable stars identified in the field of NGC\,2506. Each panel is folded with the estimated period and shown over two phase cycles. The error bars are the propagated photometric uncertainties after the cleaning. $\Delta R$ is the differential magnitude between the reference star and variable star. The top of each panel provides the internal star ID, membership status, and variability class. $M$ and $F$ represent the variables as cluster members (blue) and field stars (red), respectively. Variability classes (Class) are abbreviated as follows: DSCT = $\delta$~Scuti, GDOR = $\gamma$~Doradus, ROT = rotational variable, EB = eclipsing binary, AMB = ambiguous variable, and UNKNOWN = unclassified variable.}
\label{fig:ngc2506_phase_p1}
\end{figure*}
%
\begin{figure*}
\figurenum{1}
\centering
\includegraphics[width=1.00\textwidth, height=0.91\textwidth]{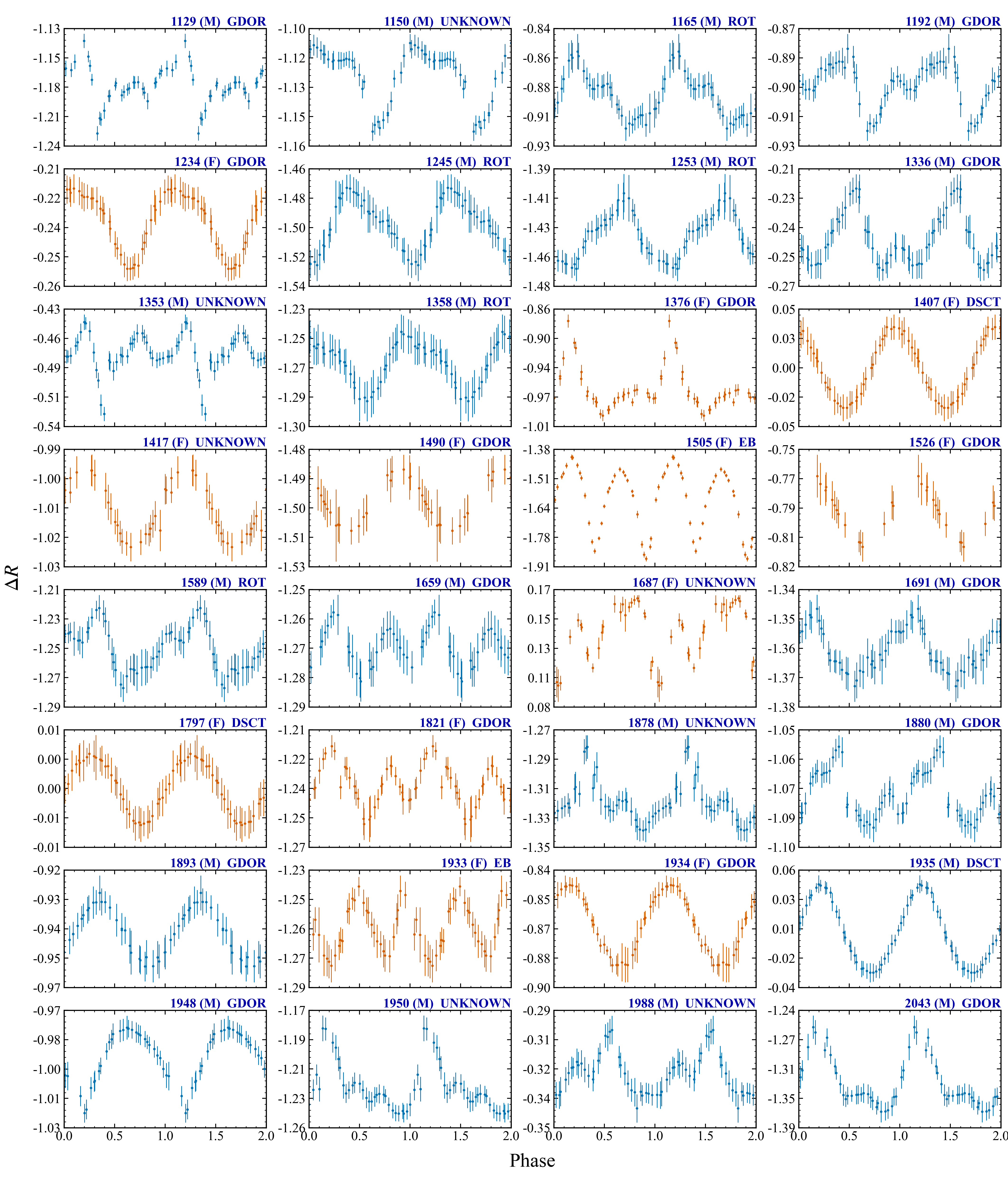}
\caption{Continued.}
\label{fig:ngc2506_phase_p2}
\end{figure*}

\setcounter{figure}{1}

%
\begin{figure*}
\centering
\includegraphics[width=1.00\textwidth, height=0.91\textwidth]{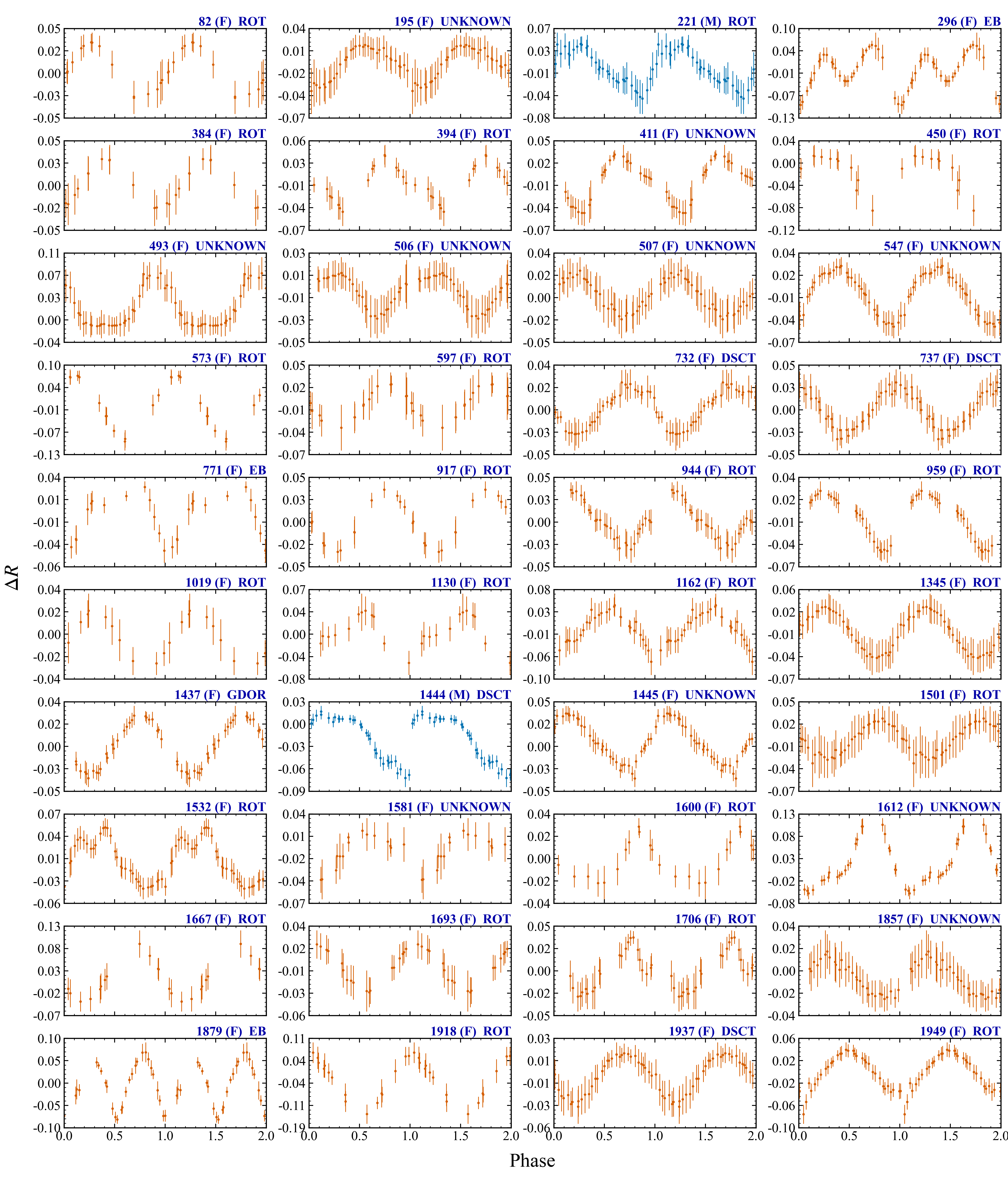}
\caption{Same as Figure~\ref{fig:ngc2506_phase_p1} but for the 78 variables identified in the field of NGC\,6709.}
\label{fig:ngc6709_phase_p1}
\end{figure*}
%
\begin{figure*}
\figurenum{2}
\centering
\includegraphics[width=1.00\textwidth, height=0.91\textwidth]{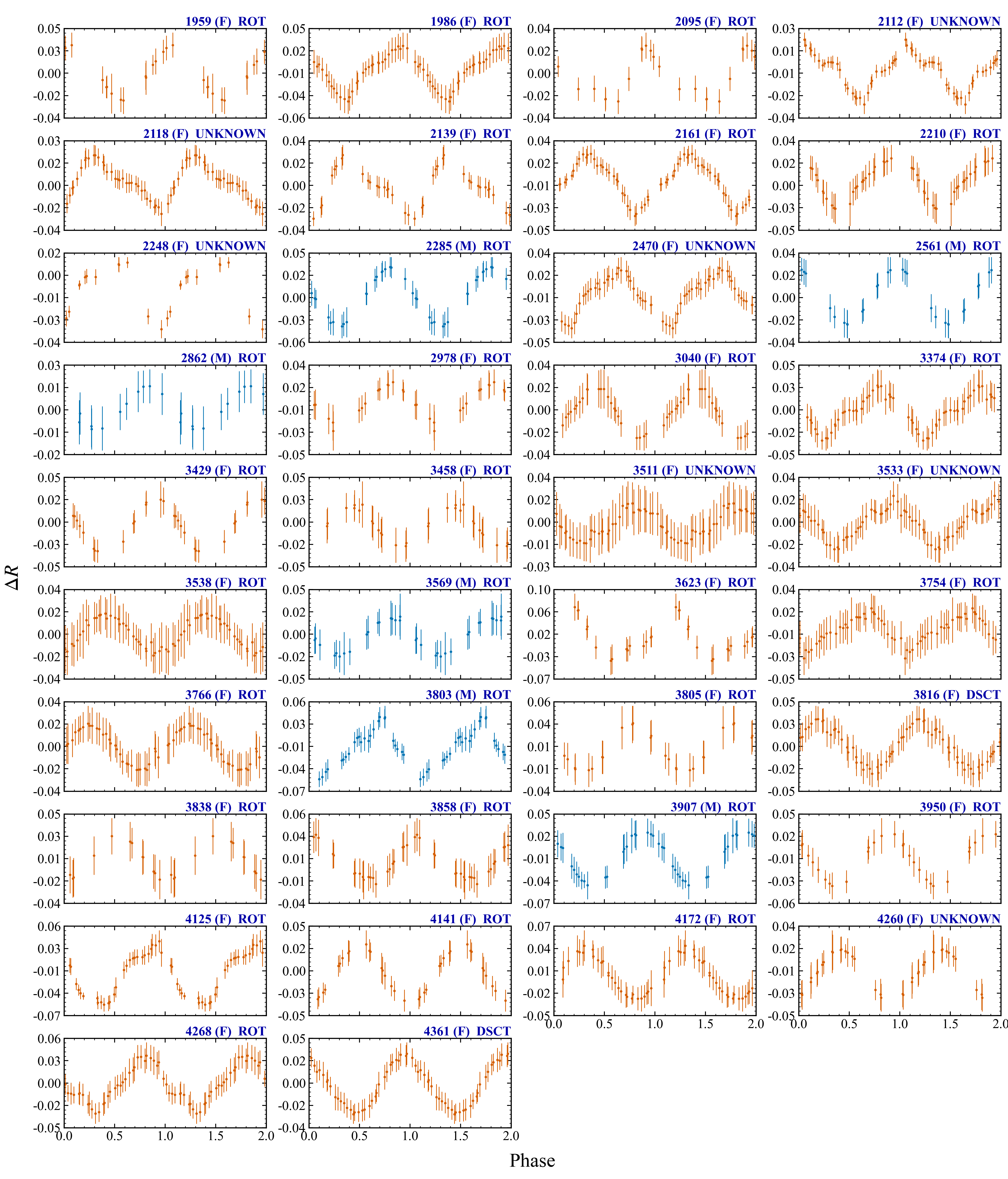}
\caption{Continued.}
\end{figure*}
\setcounter{figure}{2}
%
\subsection{Construction of Phase Folded Light Curves}\label{sec:plc}
Once a period, $P$, is accepted, the cleaned light curve is constructed through an iterative cleaning sequence that targets the phase diagram specifically, as distinct from the raw time-series. This separation is important, because the periodogram's period selection can be robust even when the phase diagram still contains visible night level offsets, and those offsets must be identified and corrected. To implement this, a Fourier template with a bounded number of harmonics is fitted to the binned folded data. Points lying more than 2$\sigma$ from the template are marked for potential removal. Night-level offsets are identified by checking whether all points from a single night share a consistent residual offset with respect to the template. If so, a shift is applied to align that night with the ensemble. 

The period uncertainties, $\sigma_P$, were estimated using two complementary night-based methods to account for correlated night-to-night errors and uneven temporal coverage. The first method is a bootstrap approach in which we multiply the fit residuals for each night by a randomly assigned sign; the second is a jackknife approach in which we omit one night at a time. We adopted the larger of the two resulting uncertainty estimates, thereby assigning larger uncertainties to stars with sparse temporal coverage or periods constrained by only a few observing nights. The smallest uncertainties, $10^{-6}$~day, correspond to nine stars with $P < 0.14$~day, which complete approximately 5700--18,000 cycles over the respective observational baselines of 1028 and 584~days for NGC\,2506 and NGC\,6709. As an independent consistency check, we also calculated the analytic period uncertainties following \citet{1999DSSN...13...28M}. This method depends on the number of data points, the observational time baseline, the rms scatter of the residuals, and the amplitude of the strongest Fourier component, while assuming uncorrelated noise. The resulting analytic uncertainties were smaller than our adopted $\sigma_P$ values by median factors of 5.6 and 9.5 for NGC\,2506 and NGC\,6709, respectively. This difference is expected, as our night-based approach also accounts for correlated night-to-night errors. For the same reason, we did not impose a threshold on the analytic false-alarm probability (FAP) of the Lomb--Scargle peak, as its calculation also assumes uncorrelated noise.

Our variable star selection criteria yield 64 variable stars in NGC\,2506 and 78 variable stars in NGC\,6709. The derived periods for these variables span 0.06 to 11.1 days in NGC\,2506 and 0.07 to 11.6 days for those in NGC\,6709. In Figures~\ref{fig:ngc2506_phase_p1} and \ref{fig:ngc6709_phase_p1}, we present the phase-folded $R$-band light curves of the 64 variable stars identified in the field of NGC\,2506 and the 78 identified in the field of NGC\,6709. The corresponding star ID is marked at the top of each panel. For better visibility, each light curve is plotted over two consecutive phase cycles.
\section{Pipeline for Classification of Variable Stars}\label{sec:classification}
The pipeline scheme is organized into three stages: training-set assembly, feature engineering, and classifier training with prediction. The classifier targets nine variability classes: RR Lyrae (RRLYR), $\delta$ Scuti (DSCT), $\gamma$ Doradus (GDOR), classical Cepheids (CEP), eclipsing binaries (EB), Miras (MIRA), semi-regular variables (SRV), rotational variables (ROT), and RS Canum Venaticorum systems (RS) \citep{2011ApJ...733...10R,2016A&A...587A..18K}.
\subsection{Training Set Assembly}
Training samples are drawn from published \textit{Gaia} DR3, OGLE, and TESS based catalogues. RR Lyrae and Cepheid samples are taken from the \textit{Gaia} DR3 SOS tables \citep{2023A&A...674A..18C,2023A&A...674A..17R}; rotational variables and RS CVn systems use the \textit{Gaia} DR3 rotational modulation and general classification products \citep{2023A&A...674A..20D,2023A&A...674A..14R}, with the overall \textit{Gaia} variability processing described by \citet{2023A&A...674A..13E}. The $\delta$ Scuti and $\gamma$ Doradus samples come from the TESS validated catalogue of \citet{2024RNAAS...8..110Z}. Eclipsing binaries, Miras, and semi-regular variables come from the corresponding OGLE catalogues \citep{2016AcA....66..405S,2022ApJS..260...46I}. For classes whose light curves were retrieved from TESS, we used TESS observations \citep{2015JATIS...1a4003R} accessed with Lightkurve and astroquery \citep{2018ascl.soft12013L,2019AJ....157...98G}. The pipeline targets 2500 candidate stars per class. Eight of the nine classes reach that target within fifteen rows of it, with RR Lyrae, $\delta$ Scuti, $\gamma$ Doradus, eclipsing binaries, Miras and rotational variables at 2500 each, RS CVn systems at 2498 and semi-regular variables at 2485, while classical Cepheids at 1683. The final clean training table therefore contains 21\,666 rows and is mildly imbalanced in one class only.
\subsection{Feature Engineering and Standardization}
The classifier uses nine features: $\log P$, amplitude, absolute \textit{Gaia} absolute magnitude ($M_{G,0}$) and \textit{Gaia} color $(BP-RP)_0$, skewness, the Stetson $J$ index, a Cepheid Wesenheit residual $\Delta W_\mathrm{cep}$, and the Fourier amplitude ratios $R_{21}$ and $R_{31}$. Here, skewness quantifies the asymmetry of the distribution of light-curve values about its mean, while the Stetson index \(J\) characterizes the strength of correlated brightness variations relative to the quoted photometric uncertainties. $\Delta W_\mathrm{cep}$ is defined as $\Delta W_\mathrm{cep} = [W - (a\log P + b)]/\sigma_W$, where $W = M_G - 1.90\,(BP-RP)$ is the Wesenheit magnitude in the \textit{Gaia} bands, with the colour coefficient of \citet{2019A&A...625A..14R}, and $M_G$ is the absolute $G$ magnitude. This feature helps identify objects whose periods, brightnesses, and colours are consistent with those of Cepheids. For non-Cepheid variables, $\Delta W\_\mathrm{cep}$ is calculated in the same way using their respective periods and quantifies their offsets from the extrapolated Cepheid relation, which differs systematically between classes. Periods enter in log space to compress the dynamic range, and the amplitude ratios $R_{21}$ and $R_{31}$ are dimensionless. The absolute magnitude and colour fed to the classifier are corrected for extinction and distance values obtained from \textit{Gaia} \citep{Bailer-Jones_2021_gaia_dist}, which place the cluster stars on the same photometric system as the training set. All 64 variable stars in NGC\,2506 and 78 variable stars in NGC\,6709 carry a de-reddened colour-magnitude diagram (CMD) position.
\subsubsection{Physical Significance of the Nine Features}
The nine features fall into four physical groups: a timescale term ($\log P$), an amplitude and shape group (amplitude, skewness, $R_{21}$, $R_{31}$), a CMD position group ($M_{G,0}$, $(BP-RP)_0$, $\Delta W_\mathrm{cep}$), and a detection quality term (the Stetson $J$ index). $\log P$ is the single most diagnostic feature: the period is set by the mean stellar density through the pulsation relation $P\sqrt{\rho} \approx \mathrm{const}$, so it directly encodes evolutionary state and position in the instability strip, and the logarithm compresses a dynamic range running from the $\sim$0.06 d of high amplitude $\delta$ Scuti pulsators to the tens of days for Mira variables and slow rotators into a numerically stable interval. The peak-to-peak amplitude separates the large amplitude classes (fundamental mode RR Lyrae, high amplitude $\delta$ Scuti stars, Miras) from the low amplitude ones ($\gamma$ Doradus pulsation, rotational and ellipsoidal modulation) and reflects the driving mechanism: $\kappa$-mechanism pulsation versus starspots versus geometric eclipses. The absolute magnitude $M_G$, computed from the parallax, fixes the star's vertical position on the CMD and breaks period degeneracies between, for example, a $\delta$ Scuti pulsator and a short period eclipsing binary of similar period. The de-reddened colour $(BP-RP)_0$ is the effective temperature proxy that fixes the horizontal position: $\delta$ Scuti and RR Lyrae stars sit in the instability strip, $\gamma$ Doradus stars slightly cooler, Miras and semi-regulars far to the red, and RS CVn and spotted rotational variables among the cool active stars.
 
The light-curve skewness captures asymmetry that period and amplitude miss: fundamental mode RR Lyrae stars and Cepheids show a strongly skewed sawtooth (fast rise, slow decline), whereas sinusoidal pulsators and symmetric eclipsing systems are close to zero skew. The Stetson $J$ index measures how coherently the brightness varies across paired observations, so a high $J$ marks genuine correlated variability and a low $J$ flags marginal, noise-dominated detections \citep{1996PASP..108..851S}. It lets the forest down weight borderline signals rather than forcing them into a pulsator class. The Wesenheit residual $\Delta W_\mathrm{cep}$ is the offset of the star from the Cepheid period--Wesenheit relation,where the Wesenheit magnitude $W$ defined above is constructed to be insensitive to interstellar reddening. It isolates genuine Cepheids from impostors and supplies an extinction-free robust luminosity handle that the parallax only $M_G$ cannot, and it is the feature that most directly addresses the extinction caveat noted above. Finally, the Fourier amplitude ratios $R_{21} = A_2/A_1$ and $R_{31} = A_3/A_1$ quantify how non-sinusoidal the folded light curve is and are classical discriminators between pulsator subtypes (RRab versus RRc, bump Cepheids) and between smooth pulsation and the sharper morphology of eclipses  \citep{1981ApJ...248..291S}.
\begin{table*}
\caption{Comparison of the 19 variable stars given in \citet{2007A&A...465..965A} that are recovered within NGC 2506 and characterized through the Random-Forest prediction method. Here, the columns give variability ID in \citet{2007A&A...465..965A}, star ID in our catalogue, variability type and period in the Arentoft survey, our estimated period, percentage variation in period estimation, variability classification in our study, and confidence level. The last column gives the verdict of our comparative study with the Arentoft survey.}
\label{tab:arentoft}
\begin{tabular}{@{}l r l r r r l r c@{}}
\hline
V & ID & Arentoft type & $P_\mathrm{lit}$ (d) & $P_\mathrm{ours}$ (d) & $\Delta P$ (\%) & RF type & Conf. & Verdict \\
\hline
V1 & 150 & BS ($\delta$ Sct) & 0.0681 & 0.0682 & 0.12 & DSCT & 1.00 & \checkmark \\
V2 & 154 & BS ($\delta$ Sct) & 0.0921 & 0.0921 & 0.03 & DSCT & 1.00 & \checkmark \\
V3 & 730 & BS ($\delta$ Sct, hyb.) & 0.0815 & 0.0815 & 0.04 & DSCT & 1.00 & \checkmark \\
V7 & 750 & BS ($\delta$ Sct) & 0.0946 & 0.0946 & 0.04 & DSCT & 1.00 & \checkmark \\
V9$^{a}$ & 1118 & EB & 0.9392 & 0.9393 & 0.01 & EB & 0.75 & \checkmark \\
V11 & 1880 & $\gamma$ Dor & 0.7143 & 0.7115 & 0.39 & GDOR & 0.95 & \checkmark \\
V12 & 748 & $\gamma$ Dor & 0.7168 & 0.7065 & 1.44 & GDOR & 0.93 & \checkmark \\
V13 & 804 & $\gamma$ Dor & 1.2048 & 1.2119 & 0.59 & GDOR & 0.87 & \checkmark \\
V14 & 604 & $\gamma$ Dor & 1.1494 & 1.1498 & 0.03 & GDOR & 0.98 & \checkmark \\
V15 & 770 & $\gamma$ Dor & 1.6287 & 1.6168 & 0.73 & GDOR & 1.00 & \checkmark \\
V16 & 869 & $\gamma$ Dor & 1.2579 & 1.2725 & 1.16 & GDOR & 1.00 & \checkmark \\
V17 & 1129 & $\gamma$ Dor & 1.6502 & 1.6266 & 1.43 & GDOR & 0.97 & \checkmark \\
V19 & 119 & $\gamma$ Dor & 1.7153 & 1.7008 & 0.85 & GDOR & 0.58 & \checkmark \\
V20 & 230 & $\gamma$ Dor & 1.1876 & 1.1757 & 1.00 & GDOR & 0.98 & \checkmark \\
V22$^{b}$ & 1336 & $\gamma$ Dor & 0.7257 & 0.7147 & 1.52 & GDOR & 0.78 & \checkmark \\
V23 & 1192 & $\gamma$ Dor & 0.8562 & 0.8588 & 0.30 & GDOR & 0.95 & \checkmark \\
V24 & 1659 & $\gamma$ Dor & 1.0917 & 1.0826 & 0.83 & GDOR & 0.69 & \checkmark \\
V25 & 445 & $\gamma$ Dor & 0.8489 & 0.8462 & 0.32 & GDOR & 0.99 & \checkmark \\
V26$^{c}$ & 1687 & EB & -- & 2.8314 & -- & UNKNOWN & 0.31 & abst. \\
\hline
\end{tabular}
\end{table*}

\subsection{Classifier Architecture and Training}
The classifier is a single random forest (\texttt{RandomForestClassifier}) with 500 trees \citep{2001MachL..45....5B,2011JMLR...12.2825P},  \texttt{max\_features = sqrt}, \texttt{min\_samples\_leaf = 2}, and \texttt{class\_weight = balanced\_subsample} to handle class imbalance; no synthetic oversampling was applied. The random seed is fixed at 42 and the hyperparameters are fixed rather than tuned by search. The model predicts nine variability classes: RR Lyrae, $\delta$ Scuti, $\gamma$ Doradus, classical Cepheid, eclipsing binary, Mira, semi-regular variable, rotational variable, and RS CVn. Generalization is estimated in two complementary ways. A stratified 20\% hold-out set of 4334 stars gives an accuracy of 0.991, and an honest five-fold cross-validated truth table, in which every star's prediction comes from a fold that excluded it, gives an overall accuracy of 0.988; the per-class F1 scores and the confusion matrix are reported from these. Per-class cross-validated recall ranges from 0.977 for rotational variables to 1.000 for RR Lyrae, and the largest single confusion is 37 rotational variables assigned to RS CVn, which is astrophysically the least surprising pair in the scheme since both are spotted, magnetically active, and rotationally modulated systems.

Because the training and hold-out samples are drawn from the same survey catalogues and use the same clean feature definitions, the internal accuracy is expected to be high. The external comparison with the \citet{2007A&A...465..965A} catalogue therefore provides the more demanding validation. For each detected variable, the same nine features are extracted and passed through the forest to obtain a predicted class and confidence score. Predictions with confidence below 0.5 are returned as UNKNOWN. It is worth noting here that combining training samples from different survey catalogues may introduce systematic differences among the classes.

The feature importances, in decreasing order, are $\log P$ (0.255), amplitude (0.147), the Stetson $J$ index (0.138), $M_{G,0}$ (0.123), $R_{21}$ (0.105), $\Delta W_\mathrm{cep}$ (0.098), $(BP-RP)_0$ (0.087), $R_{31}$ (0.027), and skewness (0.022). Period therefore carries the largest share of the class information. The amplitude-and-shape features and the CMD-position features make comparable secondary contributions, while skewness is the weakest individual discriminator but remains useful as the feature that directly captures light-curve asymmetry.

Tables given in the appendix provide a more detailed assessment of the cross-validated performance of the random-forest classifier. The confusion matrix in Table 8 is constructed entirely from out-of-fold predictions, so that each training object is classified by a model that did not include that object during training. Out of the 21,666 stars in the training sample, 21,409 are recovered in their catalogue classes, corresponding to an overall cross-validated accuracy of 98.81\%. The classification is highly stable for most variability classes, with only limited confusion between neighbouring or physically similar classes. The largest single confusion occurs for rotational variables, where 37 objects are classified as RS CVn systems; smaller cross-classifications are also seen between $\delta$ Scuti and $\gamma$ Doradus stars and among some of the long-period variable classes. Such confusion is expected because several of these classes can show overlapping periods, amplitudes, colours, and light-curve morphologies. Table 9 summarizes the corresponding precision, recall, and F1 scores for each variability class. All nine classes achieve F1 scores above 0.98, with a macro-averaged F1 score of 0.988, showing that the classifier maintains a consistently high performance across the full set of variability classes rather than being dominated by only a few well-represented categories.
\subsection{Validation Against the Arentoft Catalogue}\label{sec:validation}
A positional cross-match between the NGC\,2506 sample and the previously published variable star catalogue of \citet{2007A&A...465..965A}, which contains 28 variables, recovers 19 known variables in the selected sample. One of these, V26, has no published period in that catalogue. Among the remaining 18 variables that have a published period, all agree with a literature mode to better than about 1.5\%. Notably, the eclipsing binary V9 is recovered at its full orbital period ($P_\mathrm{orb}=0.9393$ d against the literature $0.9392$ d). The full star-by-star comparison, including the classifier predictions, is given in Table~\ref{tab:arentoft}. Here, a confidence score of 1.00 indicates strong support for the assigned classification within the fitted model. Objects for which the confidence score does not meet the required threshold of 0.50 are classified as UNKNOWN. The agreement with previously known objects provides a useful consistency check for the classification of the training-source population.

The class examination of these variables provides a direct external test of the classifier, which is tasked to recover their types from the nine features alone. The outcome is summarized alongside the period comparison in Table~\ref{tab:arentoft}. All four recovered $\delta$ Scuti / blue-straggler stars (V1, V2, V3, V7) are classified correctly as DSCT at confidence 1.00. All thirteen recovered $\gamma$ Doradus stars (V11--V25) are classified correctly as GDOR, at confidences from 0.58 to 1.00, and this includes stars whose periods carry a small one-day-alias offset in earlier reductions, showing that the type prediction is robust to modest period error. The short-period eclipsing binary V9 is correctly typed as EB at 0.75. The remaining case is the eclipsing binary V26, which has no published period and falls below the confidence threshold to UNKNOWN at 0.31. 

Cluster-wise, 7 of the 64 NGC\,2506 detections and 17 of the 78 NGC\,6709 detections are returned as UNKNOWN, the higher NGC\,6709 fraction reflecting its young, rotation-dominated, and heavily contaminated field. The period recovery of the pipeline is therefore robustly validated, and the survey-trained classifier transfers cleanly for the $\delta$ Scuti and $\gamma$ Doradus classes; we nonetheless present the machine classifications as supplementing rather than replacing the period- and CMD-based identifications.

Nine variables reported by \citet{2007A&A...465..965A}-V4 (ID 903), V5 (1151), V6 (159), V8 (779), V10 (797), V18 (184), V21 (1141), V27 (74), and V28 (1524)-were not retained in our final NGC\,2506 catalogue because their variability could not be recovered securely by the uniform $R$-band pipeline. V5 and V27 had usable measurements in only approximately 34--35\,\% of the frames, resulting in inadequate phase coverage. V4 is a detached eclipsing binary whose variability is concentrated within relatively brief eclipse intervals, and the available in-eclipse measurements were insufficient to establish a repeatable eclipse sequence against the night-to-night photometric scatter. V18 is a low amplitude, multiperiodic $\gamma$ Doradus star with two published $B$-band mode amplitudes of approximately 8.9 and 3.8\,mmag, both below the typical single frame uncertainty of our differential $R$-band measurements ($\sim18$\,mmag); its low-frequency signal was also affected by the daily sampling window. For V28, although a period close to the literature value was recovered, the observed phase modulation is comparable to or smaller than the typical photometric uncertainties, preventing a secure detection. Although V6, V8, V10, and V21 had substantially better temporal coverage, their periodograms contained weak or competing peaks and did not yield stable, coherent phase folded light curves. These nine objects are therefore recognized as previously known variables but are excluded from our final sample because their variability was not independently recovered with sufficient confidence from the present analysis.
\subsection{Catalog of Variable Stars}
In NGC\,2506, we classified the 64 variables detected in the present study. The variability class is dominated by $\gamma$ Doradus stars (36), followed by rotational variables (10), $\delta$ Scuti stars (7), and eclipsing binaries (3). One star (ID 134) is classified as an eclipsing binary by the classifier, however, this appears to  a misclassification, as its light curve exhibits a brightening confined to a short segment of the observations rather than an eclipse-like variation. We therefore classify this star as ambiguous, AMB, in our catalog. \textit{Gaia} DR3 lists this star in the DSCT/GDOR/SXPHE group (Table~7). Seven stars fall below the 0.50 confidence threshold and are returned as UNKNOWN. In NGC\,6709 the classified population is dominated by rotational variables (51 of 78), along with 6 $\delta$~Scuti stars, 1 $\gamma$~Doradus variable, 3 eclipsing binaries, and 17 UNKNOWN. Of the 17 UNKNOWN variables, six have ROT as their nearest class, five GDOR, and six DSCT.

In Table~\ref{tab:ngc2506_varcat} and Table~\ref{tab:ngc6709_varcat}, we give a catalogue of the 64 variables and 78 variables identified in the field of NGC\,2506 and NGC\,6709, respectively. For the variable stars found in NGC\,2506, the periods span more than two orders of magnitude, from approximately $0.06$ days at the short-period end, characteristic of high-amplitude $\delta$ Scuti pulsators and blue straggler variables, up to about $11$ days at the long-period end, characteristic of slow rotational modulators and detached eclipsing binaries. For the variable stars in the cluster NGC\,6709, we find periods spanning approximately 0.07 to 11.6 days.
\startlongtable
\begin{deluxetable}{rcccccccccccc}
\tablecaption{Catalogue of the 64 variable stars identified in the field of NGC\,2506. The columns give the internal variable-star ID, Gaia DR3 source ID, coordinates, Gaia $G$ magnitude and $BP-RP$ colour, adopted period with its $1\sigma$ uncertainty, peak-to-peak $R$-band amplitude, membership probability from proper motion and parallax ($P_{\rm mem}$,
equation~\ref{eq:pm_probability}), membership class (M or F), variability class, and classification confidence.}
\label{tab:ngc2506_varcat}
\setlength{\tabcolsep}{2.4pt}
\tablewidth{0pt}
\tabletypesize{\scriptsize}
\tablehead{
\colhead{ID} & \colhead{Gaia ID} & \colhead{$\alpha$} & \colhead{$\delta$} & \colhead{$G$} & \colhead{$BP-RP$} & \colhead{$P$} & \colhead{$\sigma_P$} & \colhead{$A_R$} & \colhead{$P_{\rm mem}$} & \colhead{Mem.} & \colhead{Class} & \colhead{Conf.} \\
\colhead{} & \colhead{} & \colhead{(deg)} & \colhead{(deg)} & \colhead{(mag)} & \colhead{(mag)} & \colhead{(d)} & \colhead{(d)} & \colhead{(mag)} & \colhead{} & \colhead{} & \colhead{} & \colhead{}
}
\startdata
85 & 3038044777529197184 & 119.992771 & -10.786211 & 16.336 & 0.659 & 11.116 & 0.028 & 0.113 & 0.99995 & M & ROT & 0.63 \\
118 & 3038045460426708096 & 120.038446 & -10.776169 & 15.952 & 0.600 & 0.72897 & 0.00007 & 0.054 & 0.99992 & M & GDOR & 0.63 \\
119 & 3038044914968186112 & 119.957013 & -10.776494 & 14.966 & 0.569 & 1.7008 & 0.0004 & 0.095 & 0.99998 & M & GDOR & 0.58 \\
134 & 3038045533443961856 & 120.030596 & -10.770522 & 14.867 & 0.598 & 0.91714 & 0.00009 & 0.054 & 0.99998 & M & AMB & 0.79 \\
150 & 3038044880608396672 & 119.992058 & -10.764989 & 13.630 & 0.367 & 0.068184 & 0.000001 & 0.014 & 0.99996 & M & DSCT & 1.00 \\
154 & 3038045052407110656 & 119.973471 & -10.763325 & 14.464 & 0.438 & 0.092128 & 0.000001 & 0.148 & 0.90216 & M & DSCT & 1.00 \\
180 & 3038056562919559168 & 119.864454 & -10.755311 & 16.510 & 1.258 & 0.89309 & 0.00010 & 0.057 & $<$0.00001 & F & ROT & 0.92 \\
218 & 3038056906517986048 & 119.960275 & -10.734008 & 15.872 & 0.600 & 0.87827 & 0.00010 & 0.045 & 0.99993 & M & ROT & 0.55 \\
229 & 3038046594294781056 & 120.006504 & -10.730158 & 15.554 & 0.563 & 0.793946 & 0.000026 & 0.060 & 0.99995 & M & GDOR & 0.85 \\
230 & 3038046598595269376 & 120.003446 & -10.729672 & 15.053 & 0.586 & 1.17573 & 0.00023 & 0.046 & 0.99996 & M & GDOR & 0.98 \\
279 & 3038047217070489728 & 120.041313 & -10.687317 & 15.166 & 0.593 & 1.13028 & 0.00018 & 0.053 & 0.99950 & M & GDOR & 0.99 \\
358 & 3038039211251554944 & 120.092183 & -10.909403 & 15.924 & 0.638 & 1.12498 & 0.00005 & 0.052 & 0.99994 & M & ROT & 0.59 \\
445 & 3038040138964539392 & 120.021942 & -10.858000 & 15.148 & 0.560 & 0.84617 & 0.00011 & 0.074 & 0.99986 & M & GDOR & 0.99 \\
453 & 3038043128261811200 & 119.986321 & -10.856392 & 15.590 & 0.762 & 1.73185 & 0.00028 & 0.092 & $<$0.00001 & F & GDOR & 0.84 \\
479 & 3038043196981288448 & 119.979958 & -10.847094 & 15.447 & 0.554 & 1.2400 & 0.0004 & 0.084 & 0.99998 & M & GDOR & 0.98 \\
527 & 3038043437499449088 & 119.979950 & -10.833339 & 14.891 & 0.598 & 1.78893 & 0.00032 & 0.050 & 0.95820 & M & GDOR & 0.99 \\
531 & 3038043574938346624 & 120.028104 & -10.832033 & 15.875 & 0.645 & 0.86829 & 0.00011 & 0.058 & 0.99997 & M & GDOR & 0.65 \\
602 & 3038043643657822720 & 120.016296 & -10.812819 & 15.989 & 0.626 & 0.70176 & 0.00006 & 0.088 & 0.99993 & M & GDOR & 0.55 \\
604 & 3038043884176031104 & 119.982296 & -10.811522 & 15.303 & 0.573 & 1.14977 & 0.00017 & 0.054 & 0.99998 & M & GDOR & 0.98 \\
616 & 3038043678017527936 & 120.039233 & -10.809208 & 13.966 & 0.672 & 0.80132 & 0.00009 & 0.033 & $<$0.00001 & F & GDOR & 0.87 \\
674 & 3038043746737011968 & 120.026746 & -10.799361 & 15.366 & 0.563 & 0.88466 & 0.00018 & 0.224 & 0.97180 & M & GDOR & 0.89 \\
730 & 3038044674449987584 & 119.991054 & -10.788992 & 14.706 & 0.458 & 0.081536 & 0.000001 & 0.074 & 0.99991 & M & DSCT & 1.00 \\
748 & 3038043987255738752 & 120.020929 & -10.786342 & 15.441 & 0.552 & 0.70650 & 0.00004 & 0.044 & 0.99972 & M & GDOR & 0.93 \\
750 & 3038044674450007296 & 119.972608 & -10.786781 & 14.630 & 0.513 & 0.094558 & 0.000001 & 0.020 & 0.99964 & M & DSCT & 1.00 \\
770 & 3038044674449990912 & 119.985579 & -10.784197 & 14.906 & 0.565 & 1.61684 & 0.00013 & 0.049 & 0.99990 & M & GDOR & 1.00 \\
804 & 3038044055975213312 & 120.019446 & -10.777508 & 15.530 & 0.562 & 1.21194 & 0.00012 & 0.049 & 0.99997 & M & GDOR & 0.87 \\
869 & 3038044846248663552 & 119.990408 & -10.769233 & 15.271 & 0.533 & 1.27246 & 0.00014 & 0.106 & 0.99998 & M & GDOR & 1.00 \\
986 & 3038046323717357952 & 120.021858 & -10.752769 & 14.966 & 0.570 & 0.79079 & 0.00006 & 0.047 & 0.99997 & M & GDOR & 0.95 \\
992 & 3038045086766831872 & 119.979817 & -10.751864 & 16.057 & 0.549 & 1.18618 & 0.00019 & 0.102 & $<$0.00001 & F & GDOR & 0.66 \\
1035 & 3038045121126592768 & 119.958446 & -10.744858 & 15.657 & 0.581 & 1.65957 & 0.00024 & 0.049 & 0.99995 & M & GDOR & 0.56 \\
1067 & 3038046564235549312 & 119.995808 & -10.739047 & 16.013 & 0.606 & 0.77427 & 0.00005 & 0.046 & 0.99984 & M & ROT & 0.53 \\
1118 & 3038046495516029952 & 120.022371 & -10.727436 & 15.214 & 0.588 & 0.93925 & 0.00004 & 0.171 & 0.99997 & M & EB & 0.75 \\
1129 & 3038046529875758208 & 120.030946 & -10.725839 & 15.420 & 0.570 & 1.62663 & 0.00016 & 0.143 & 0.99996 & M & GDOR & 0.97 \\
1150 & 3038046663018910976 & 119.990729 & -10.722111 & 14.824 & 0.986 & 0.92027 & 0.00005 & 0.050 & 0.99998 & M & UNKNOWN & 0.47 \\
1165 & 3038057524992220672 & 119.860829 & -10.722381 & 16.019 & 0.706 & 0.79206 & 0.00006 & 0.083 & 0.99997 & M & ROT & 0.55 \\
1192 & 3038046667314751232 & 119.990308 & -10.715117 & 15.150 & 0.596 & 0.85877 & 0.00004 & 0.062 & 0.99997 & M & GDOR & 0.95 \\
1234 & 3038046907832855936 & 120.042325 & -10.707103 & 14.962 & 0.711 & 0.89212 & 0.00008 & 0.047 & $<$0.00001 & F & GDOR & 0.93 \\
1245 & 3038046804749360768 & 120.006792 & -10.704772 & 16.558 & 0.693 & 0.628286 & 0.000033 & 0.069 & 0.99979 & M & ROT & 0.85 \\
1253 & 3038058521424469248 & 119.998429 & -10.703375 & 16.501 & 0.747 & 0.70593 & 0.00005 & 0.083 & 0.99995 & M & ROT & 0.88 \\
1336 & 3038047320149698816 & 120.043150 & -10.678303 & 14.934 & 0.600 & 0.71469 & 0.00006 & 0.055 & 0.99998 & M & GDOR & 0.78 \\
1353 & 3038058280906416896 & 119.887733 & -10.676103 & 15.269 & 0.617 & 0.88876 & 0.00006 & 0.075 & 0.99997 & M & UNKNOWN & 0.47 \\
1358 & 3038059552216693760 & 119.921733 & -10.672794 & 16.081 & 0.676 & 0.83831 & 0.00008 & 0.061 & 0.99988 & M & ROT & 0.63 \\
1376 & 3038059066881760000 & 120.029462 & -10.667422 & 15.329 & 0.828 & 2.4246 & 0.0007 & 0.131 & $<$0.00001 & F & GDOR & 0.50 \\
1407 & 3038059650995977856 & 119.955000 & -10.658525 & 15.245 & 0.838 & 0.135635 & 0.000001 & 0.078 & $<$0.00001 & F & DSCT & 0.94 \\
1417 & 3038070822210712704 & 120.063117 & -10.655614 & 13.968 & 1.299 & 3.3537 & 0.0014 & 0.051 & $<$0.00001 & F & UNKNOWN & 0.44 \\
1490 & 3038070959649635840 & 120.089579 & -10.631400 & 15.436 & 0.865 & 3.3858 & 0.0019 & 0.078 & $<$0.00001 & F & GDOR & 0.60 \\
1505 & 3038060136332143872 & 119.977083 & -10.627464 & 16.539 & 1.021 & 0.347240 & 0.000003 & 0.460 & $<$0.00001 & F & EB & 0.72 \\
1526 & 3038060308130857856 & 119.949708 & -10.619850 & 15.590 & 0.656 & 4.4758 & 0.0025 & 0.120 & $<$0.00001 & F & GDOR & 0.65 \\
1589 & 3038040242043722496 & 120.061042 & -10.879958 & 15.610 & 0.573 & 0.72217 & 0.00007 & 0.060 & 0.99996 & M & ROT & 0.53 \\
1659 & 3038040654360547968 & 120.055429 & -10.830161 & 15.224 & 0.554 & 1.0826 & 0.0008 & 0.048 & 0.99996 & M & GDOR & 0.69 \\
1687 & 3038042097469483136 & 120.110187 & -10.810753 & 12.805 & 1.297 & 2.8314 & 0.0009 & 0.110 & $<$0.00001 & F & UNKNOWN & 0.31 \\
1691 & 3038043849816256896 & 120.010267 & -10.808606 & 15.097 & 0.564 & 0.84508 & 0.00009 & 0.052 & 0.99997 & M & GDOR & 0.96 \\
1797 & 3038059242978939776 & 120.001996 & -10.658947 & 12.374 & 0.432 & 0.056879 & 0.000001 & 0.014 & $<$0.00001 & F & DSCT & 1.00 \\
1821 & 3038036806070053120 & 119.887108 & -10.908206 & 14.219 & 0.867 & 1.61252 & 0.00024 & 0.038 & $<$0.00001 & F & GDOR & 0.57 \\
1878 & 3038043746737030144 & 120.022279 & -10.812042 & 15.714 & 0.672 & 0.72663 & 0.00004 & 0.070 & 0.99929 & M & UNKNOWN & 0.44 \\
1880 & 3038043643657819392 & 120.019354 & -10.811797 & 15.383 & 0.573 & 0.71151 & 0.00005 & 0.058 & 0.99989 & M & GDOR & 0.95 \\
1893 & 3038044777529199360 & 119.989183 & -10.782306 & 15.213 & 0.604 & 3.4755 & 0.0011 & 0.059 & 0.99876 & M & GDOR & 0.89 \\
1933 & 3038039520489171712 & 120.090850 & -10.872975 & 14.821 & 0.933 & 0.81732 & 0.00006 & 0.101 & $<$0.00001 & F & EB & 0.78 \\
1934 & 3038038043020619520 & 119.880467 & -10.870117 & 12.299 & 0.511 & 0.548530 & 0.000015 & 0.082 & $<$0.00001 & F & GDOR & 0.66 \\
1935 & 3038039589208606464 & 120.118713 & -10.861478 & 14.700 & 0.526 & 0.087754 & 0.000001 & 0.093 & 0.99995 & M & DSCT & 1.00 \\
1948 & 3038043815457050368 & 119.989617 & -10.816106 & 14.720 & 0.556 & 0.92334 & 0.00009 & 0.057 & 0.99998 & M & GDOR & 1.00 \\
1950 & 3038043746737013504 & 120.029562 & -10.804656 & 15.583 & 0.698 & 0.631594 & 0.000027 & 0.089 & 0.99997 & M & UNKNOWN & 0.41 \\
1988 & 3038047178410345600 & 120.026596 & -10.689283 & 15.159 & 0.625 & 0.64239 & 0.00007 & 0.097 & 0.99994 & M & UNKNOWN & 0.46 \\
2043 & 3037992378928074240 & 120.153954 & -10.892433 & 15.395 & 0.582 & 0.86052 & 0.00006 & 0.158 & 0.97218 & M & GDOR & 0.85 \\
\enddata
\tablecomments{$P_{\rm mem}$ is the membership probability from proper motion and parallax (Section~\ref{sec:membership}), given to three decimal places. Values $>0.999$ and $<0.001$ are given as limits, since the precision of formally more extreme values is limited by the assumed model rather than by the data. Mem.\ gives the membership class: M for cluster members ($P_{\rm mem}\geq0.5$) and F for field stars. Stars with $\epsilon_\varpi\geq0.2$\,mas were excluded from the membership fit; they have no $P_{\rm mem}$ (``\nodata'') and are classed as F. The classification confidence (Conf.) reflects the reliability of the assigned variability class.}
\end{deluxetable}
\vspace{-0.5cm}
\startlongtable
\begin{deluxetable}{rcccccccccccc}
\tablecaption{Catalogue of the 78 variable stars identified in the field of NGC\,6709. Columns are the same as in Table~\ref{tab:ngc2506_varcat}.
\label{tab:ngc6709_varcat}}
\setlength{\tabcolsep}{2.4pt}
\tablewidth{0pt}
\tabletypesize{\scriptsize}
\tablehead{
\colhead{ID} & \colhead{Gaia ID} & \colhead{$\alpha$} & \colhead{$\delta$} & \colhead{$G$} & \colhead{$BP-RP$} & \colhead{$P$} & \colhead{$\sigma_P$} & \colhead{$A_R$} & \colhead{$P_{\rm mem}$} & \colhead{Mem.} & \colhead{Class} & \colhead{Conf.} \\
\colhead{} & \colhead{} & \colhead{(deg)} & \colhead{(deg)} & \colhead{(mag)} & \colhead{(mag)} & \colhead{(d)} & \colhead{(d)} & \colhead{(mag)} & \colhead{} & \colhead{} & \colhead{} & \colhead{}
}
\startdata
82 & 4311527800882527616 & 282.666750 & 10.165917 & 15.202 & 1.042 & 1.1569 & 0.0013 & 0.070 & $<$0.00001 & F & ROT & 0.93 \\
195 & 4311551234226023424 & 282.696375 & 10.174250 & 15.672 & 1.374 & 0.147086 & 0.000005 & 0.044 & $<$0.00001 & F & UNKNOWN & 0.38 \\
221 & 4311547866971509120 & 282.819708 & 10.177417 & 15.560 & 1.185 & 0.246617 & 0.000021 & 0.067 & 0.99631 & M & ROT & 0.66 \\
296 & 4311550748872498560 & 282.770875 & 10.181972 & 13.774 & 1.254 & 0.31701 & 0.00016 & 0.120 & $<$0.00001 & F & EB & 0.52 \\
384 & 4311550959348060928 & 282.758667 & 10.189361 & 15.933 & 1.855 & 4.320 & 0.013 & 0.060 & $<$0.00001 & F & ROT & 0.96 \\
394 & 4311550959348040064 & 282.776167 & 10.190528 & 15.443 & 2.033 & 2.1208 & 0.0027 & 0.057 & $<$0.00001 & F & ROT & 0.97 \\
411 & 4311551371664964864 & 282.727708 & 10.191278 & 13.926 & 1.895 & 0.67733 & 0.00009 & 0.075 & $<$0.00001 & F & UNKNOWN & 0.37 \\
450 & 4311549344440228608 & 282.863917 & 10.194278 & 16.455 & 1.909 & 4.781 & 0.007 & 0.079 & $<$0.00001 & F & ROT & 0.98 \\
493 & 4311551371635173888 & 282.719917 & 10.197778 & 16.232 & 1.289 & 0.101880 & 0.000001 & 0.106 & $<$0.00001 & F & UNKNOWN & 0.41 \\
506 & 4311550856268788352 & 282.816125 & 10.199250 & 15.653 & 1.952 & 0.181460 & 0.000005 & 0.041 & $<$0.00001 & F & UNKNOWN & 0.43 \\
507 & 4311551440384463104 & 282.719833 & 10.198778 & 16.180 & 2.008 & 0.153640 & 0.000008 & 0.046 & $<$0.00001 & F & UNKNOWN & 0.41 \\
547 & 4311551474744201600 & 282.724375 & 10.202444 & 13.865 & 1.703 & 0.236949 & 0.000016 & 0.067 & $<$0.00001 & F & UNKNOWN & 0.47 \\
573 & 4311549447519449472 & 282.873000 & 10.205083 & 16.433 & 1.543 & 4.954 & 0.018 & 0.170 & $<$0.00001 & F & ROT & 1.00 \\
597 & 4311548829044084224 & 282.932833 & 10.206722 & 14.770 & 1.030 & 3.4918 & 0.0016 & 0.063 & $<$0.00001 & F & ROT & 0.92 \\
732 & 4311552363754327424 & 282.835375 & 10.216694 & 12.660 & 4.417 & 0.128751 & 0.000008 & 0.051 & $<$0.00001 & F & DSCT & 0.74 \\
737 & 4311551715262442240 & 282.686792 & 10.216306 & 13.925 & 1.757 & 0.073076 & 0.000001 & 0.061 & $<$0.00001 & F & DSCT & 0.77 \\
771 & 4311552368097274880 & 282.842542 & 10.218806 & 13.834 & 3.202 & 4.399 & 0.010 & 0.065 & $<$0.00001 & F & EB & 0.55 \\
917 & 4311551199866263168 & 282.782958 & 10.228556 & 14.922 & 1.443 & 3.5112 & 0.0026 & 0.067 & $<$0.00001 & F & ROT & 0.97 \\
944 & 4311552436816785920 & 282.829917 & 10.230889 & 15.770 & 1.209 & 0.221935 & 0.000011 & 0.067 & $<$0.00001 & F & ROT & 0.54 \\
959 & 4311551199866260736 & 282.789833 & 10.231833 & 14.800 & 2.175 & 0.82834 & 0.00031 & 0.071 & $<$0.00001 & F & ROT & 0.76 \\
1019 & 4311598719387282944 & 282.668167 & 10.235194 & 14.943 & 2.452 & 4.292 & 0.004 & 0.043 & $<$0.00001 & F & ROT & 0.92 \\
1130 & 4311549997275268480 & 282.921458 & 10.245222 & 15.935 & 1.262 & 8.010 & 0.008 & 0.102 & $<$0.00001 & F & ROT & 1.00 \\
1162 & 4311554910718390656 & 282.975583 & 10.247611 & 15.852 & 1.877 & 0.475468 & 0.000025 & 0.079 & $<$0.00001 & F & ROT & 0.89 \\
1345 & 4311555735352484224 & 282.965667 & 10.258889 & 15.555 & 1.379 & 0.32772 & 0.00005 & 0.077 & $<$0.00001 & F & ROT & 0.95 \\
1437 & 4311552299377991424 & 282.749083 & 10.264278 & 13.322 & 0.819 & 0.55598 & 0.00019 & 0.057 & $<$0.00001 & F & GDOR & 0.97 \\
1444 & 4311552986572600960 & 282.873042 & 10.265278 & 13.074 & 0.980 & 0.305227 & 0.000023 & 0.074 & 0.99493 & M & DSCT & 0.75 \\
1445 & 4311553536328521600 & 282.791000 & 10.264944 & 13.844 & 2.399 & 0.245396 & 0.000017 & 0.065 & $<$0.00001 & F & UNKNOWN & 0.42 \\
1501 & 4311555735352158336 & 282.965667 & 10.270972 & 16.159 & 1.261 & 0.367734 & 0.000018 & 0.055 & $<$0.00001 & F & ROT & 0.99 \\
1532 & 4311553089651801088 & 282.894167 & 10.272944 & 14.790 & 1.128 & 0.51666 & 0.00009 & 0.082 & $<$0.00001 & F & ROT & 0.98 \\
1581 & 4311556044589816192 & 282.962625 & 10.277778 & 14.463 & 1.888 & 4.891 & 0.014 & 0.059 & $<$0.00001 & F & UNKNOWN & 0.42 \\
1600 & 4311553089651809920 & 282.893583 & 10.278556 & 15.425 & 1.113 & 7.359 & 0.016 & 0.041 & $<$0.00001 & F & ROT & 1.00 \\
1612 & 4311555975870385920 & 282.927708 & 10.279389 & 14.130 & 3.934 & 0.84709 & 0.00015 & 0.142 & $<$0.00001 & F & UNKNOWN & 0.32 \\
1667 & 4311553772503945856 & 282.754542 & 10.281361 & 16.383 & 1.742 & 4.961 & 0.006 & 0.087 & $<$0.00001 & F & ROT & 0.97 \\
1693 & 4311553124011566208 & 282.889125 & 10.284889 & 15.822 & 1.826 & 1.26882 & 0.00012 & 0.057 & $<$0.00001 & F & ROT & 0.95 \\
1706 & 4311553124011550848 & 282.901292 & 10.285667 & 15.700 & 1.222 & 0.77525 & 0.00019 & 0.051 & $<$0.00001 & F & ROT & 1.00 \\
1857 & 4311600742266366592 & 282.751458 & 10.294694 & 16.355 & 1.654 & 0.170078 & 0.000010 & 0.049 & $<$0.00001 & F & UNKNOWN & 0.44 \\
1879 & 4311559205685858944 & 282.896000 & 10.297056 & 15.720 & 1.394 & 0.363517 & 0.000005 & 0.128 & $<$0.00001 & F & EB & 0.78 \\
1918 & 4311553879896836608 & 282.795083 & 10.299167 & 16.265 & 2.064 & 4.6169 & 0.0031 & 0.195 & $<$0.00001 & F & ROT & 0.94 \\
1937 & 4311556147669074688 & 282.957417 & 10.301056 & 14.963 & 1.786 & 0.136951 & 0.000007 & 0.039 & $<$0.00001 & F & DSCT & 0.51 \\
1949 & 4311553394554858112 & 282.874917 & 10.301472 & 15.762 & 1.591 & 0.26812 & 0.00004 & 0.067 & $<$0.00001 & F & ROT & 0.60 \\
1959 & 4311553948645485312 & 282.789042 & 10.301694 & 16.294 & 1.716 & 7.098 & 0.017 & 0.041 & $<$0.00001 & F & ROT & 0.98 \\
1986 & 4311600295601597952 & 282.686167 & 10.302972 & 15.821 & 1.209 & 0.247031 & 0.000015 & 0.059 & $<$0.00001 & F & ROT & 0.65 \\
2095 & 4311600334295081472 & 282.685875 & 10.309778 & 14.672 & 2.520 & 11.63 & 0.06 & 0.051 & $<$0.00001 & F & ROT & 0.83 \\
2112 & 4311554326602571136 & 282.797958 & 10.311417 & 13.635 & 2.403 & 0.46972 & 0.00005 & 0.037 & $<$0.00001 & F & UNKNOWN & 0.44 \\
2118 & 4311554189163560832 & 282.843208 & 10.312194 & 14.738 & 1.699 & 0.302193 & 0.000034 & 0.040 & $<$0.00001 & F & UNKNOWN & 0.46 \\
2139 & 4311554154803804160 & 282.860042 & 10.314167 & 15.263 & 1.377 & 1.7638 & 0.0007 & 0.053 & $<$0.00001 & F & ROT & 1.00 \\
2161 & 4311554154803805568 & 282.860500 & 10.315611 & 14.865 & 1.160 & 0.301541 & 0.000013 & 0.058 & 0.00219 & F & ROT & 0.71 \\
2210 & 4311554395322011776 & 282.835042 & 10.318917 & 16.041 & 1.812 & 0.69043 & 0.00010 & 0.039 & $<$0.00001 & F & ROT & 0.96 \\
2248 & 4311554189163576064 & 282.841875 & 10.321139 & 13.795 & 0.999 & 9.480 & 0.016 & 0.036 & $<$0.00001 & F & UNKNOWN & 0.30 \\
2285 & 4311559343130336128 & 282.910583 & 10.323972 & 15.993 & 1.313 & 1.39254 & 0.00017 & 0.063 & 0.99641 & M & ROT & 1.00 \\
2470 & 4311600609173050112 & 282.669083 & 10.336139 & 15.097 & 1.798 & 0.235899 & 0.000018 & 0.061 & $<$0.00001 & F & UNKNOWN & 0.32 \\
2561 & 4311560305197607296 & 282.862583 & 10.342889 & 16.016 & 1.478 & 2.32464 & 0.00008 & 0.058 & 0.99779 & M & ROT & 1.00 \\
2862 & 4311607309322456704 & 282.834708 & 10.364667 & 16.085 & 1.300 & 5.655 & 0.008 & 0.033 & 0.99447 & M & ROT & 1.00 \\
2978 & 4311560683154701312 & 282.922208 & 10.374306 & 15.653 & 1.865 & 3.860 & 0.005 & 0.037 & $<$0.00001 & F & ROT & 0.96 \\
3040 & 4311605247737789568 & 282.670833 & 10.377111 & 15.450 & 1.260 & 0.69043 & 0.00023 & 0.049 & $<$0.00001 & F & ROT & 0.99 \\
3374 & 4311602602037866496 & 282.758417 & 10.399722 & 16.335 & 1.243 & 0.358531 & 0.000031 & 0.055 & $<$0.00001 & F & ROT & 1.00 \\
3429 & 4311607893438007040 & 282.886333 & 10.404444 & 16.085 & 1.364 & 2.4386 & 0.0009 & 0.058 & $<$0.00001 & F & ROT & 1.00 \\
3458 & 4311607755999113984 & 282.842042 & 10.405972 & 16.799 & 1.275 & 4.451 & 0.011 & 0.039 & $<$0.00001 & F & ROT & 1.00 \\
3511 & 4311608473215834368 & 282.773833 & 10.409222 & 16.552 & 1.632 & 0.095898 & 0.000003 & 0.028 & $<$0.00001 & F & UNKNOWN & 0.39 \\
3533 & 4311608477554064128 & 282.784708 & 10.411028 & 15.711 & 2.189 & 0.174840 & 0.000006 & 0.035 & $<$0.00001 & F & UNKNOWN & 0.49 \\
3538 & 4311607755999127680 & 282.837458 & 10.411667 & 16.573 & 1.311 & 0.221492 & 0.000021 & 0.044 & $<$0.00001 & F & ROT & 0.52 \\
3569 & 4311561095471630848 & 282.925417 & 10.414694 & 16.252 & 1.542 & 2.412 & 0.008 & 0.066 & 0.96848 & M & ROT & 1.00 \\
3623 & 4311608511913435776 & 282.795167 & 10.417167 & 17.048 & 1.303 & 1.9382 & 0.0010 & 0.081 & $<$0.00001 & F & ROT & 1.00 \\
3754 & 4311562572940395008 & 282.927500 & 10.425667 & 16.409 & 2.011 & 0.27559 & 0.00007 & 0.045 & $<$0.00001 & F & ROT & 0.60 \\
3766 & 4311608683712187392 & 282.764167 & 10.425167 & 15.861 & 1.714 & 0.284296 & 0.000017 & 0.040 & $<$0.00001 & F & ROT & 0.60 \\
3803 & 4311608168315990656 & 282.856750 & 10.427778 & 15.457 & 1.143 & 0.64208 & 0.00017 & 0.060 & 0.99681 & M & ROT & 0.99 \\
3805 & 4311608614995796736 & 282.804875 & 10.427528 & 16.678 & 1.329 & 3.534 & 0.005 & 0.037 & $<$0.00001 & F & ROT & 1.00 \\
3816 & 4311605831853352832 & 282.727292 & 10.427694 & 15.686 & 1.393 & 0.093854 & 0.000003 & 0.048 & $<$0.00001 & F & DSCT & 0.51 \\
3838 & 4311605831853353856 & 282.728167 & 10.428722 & 16.657 & 1.670 & 4.5684 & 0.0018 & 0.041 & $<$0.00001 & F & ROT & 1.00 \\
3858 & 4311608060899073920 & 282.885750 & 10.431111 & 16.457 & 1.309 & 1.2715 & 0.0007 & 0.052 & $<$0.00001 & F & ROT & 1.00 \\
3907 & 4311608649352392704 & 282.813500 & 10.433750 & 16.704 & 1.412 & 1.2656 & 0.0008 & 0.078 & 0.99528 & M & ROT & 0.99 \\
3950 & 4311608099596472576 & 282.900833 & 10.436944 & 16.250 & 1.295 & 4.619 & 0.007 & 0.066 & $<$0.00001 & F & ROT & 1.00 \\
4125 & 4311562706044488448 & 282.953417 & 10.448111 & 14.853 & 1.972 & 0.38529 & 0.00004 & 0.080 & $<$0.00001 & F & ROT & 0.59 \\
4141 & 4311609645784665344 & 282.942042 & 10.448750 & 15.324 & 1.933 & 1.7626 & 0.0012 & 0.063 & $<$0.00001 & F & ROT & 0.96 \\
4172 & 4311609542705465728 & 282.932958 & 10.451056 & 16.237 & 1.901 & 0.535508 & 0.000027 & 0.076 & $<$0.00001 & F & ROT & 0.94 \\
4260 & 4311611810448475776 & 282.736833 & 10.456639 & 12.822 & 1.410 & 3.2764 & 0.0029 & 0.050 & $<$0.00001 & F & UNKNOWN & 0.40 \\
4268 & 4311609233467996800 & 282.808958 & 10.457889 & 15.415 & 1.717 & 0.246218 & 0.000013 & 0.068 & $<$0.00001 & F & ROT & 0.50 \\
4361 & 4311612016606913408 & 282.741542 & 10.463667 & 12.902 & 1.009 & 0.207023 & 0.000007 & 0.053 & $<$0.00001 & F & DSCT & 0.74 \\
\enddata
\end{deluxetable}

\twocolumngrid
\section{Cluster Membership}\label{sec:members}
To distinguish genuine cluster members from contaminating field stars, we implement a parametric membership analysis based on \textit{Gaia} DR3 astrometric data \citep{2023A&A...674A...1G}. The cluster and field populations are described by analytic frequency functions in proper motion and parallax, fitted jointly to the full sample and convolved with the per star measurement uncertainties, so that each star receives a single posterior membership probability rather than passing a sequence of independent cuts. The photometry is not used at any stage of the membership determination, which leaves the colour-magnitude diagram of Section~\ref{sec:cmd} available as a genuinely independent check.
\subsection{Kinematic Centre from Kernel Density Estimation on the Vector Point Diagram}\label{sec:clcentre}
We first cross-matched the detected stars within the field of view of DFOT  with \textit{Gaia} DR3, using a maximum search radius of 1 arcsec. Out of 2102 stars in NGC~2506 and 4441 stars in NGC~6709, 2101 and 4440 stars were retrieved, respectively. The unmatched star in each cluster has an angular separation of 1.1 arcsec and 1.01 arcsec from its nearest \textit{Gaia} counterpart in NGC~2506 and NGC~6709, respectively, only marginally beyond our adopted search radius, likely due to the limited astrometric precision of DFOT compared to Gaia. We therefore retained these stars as valid matches and included all stars in our subsequent analysis.

\begin{figure*}
\centering
\includegraphics[width=4.25cm, height=4.25cm]{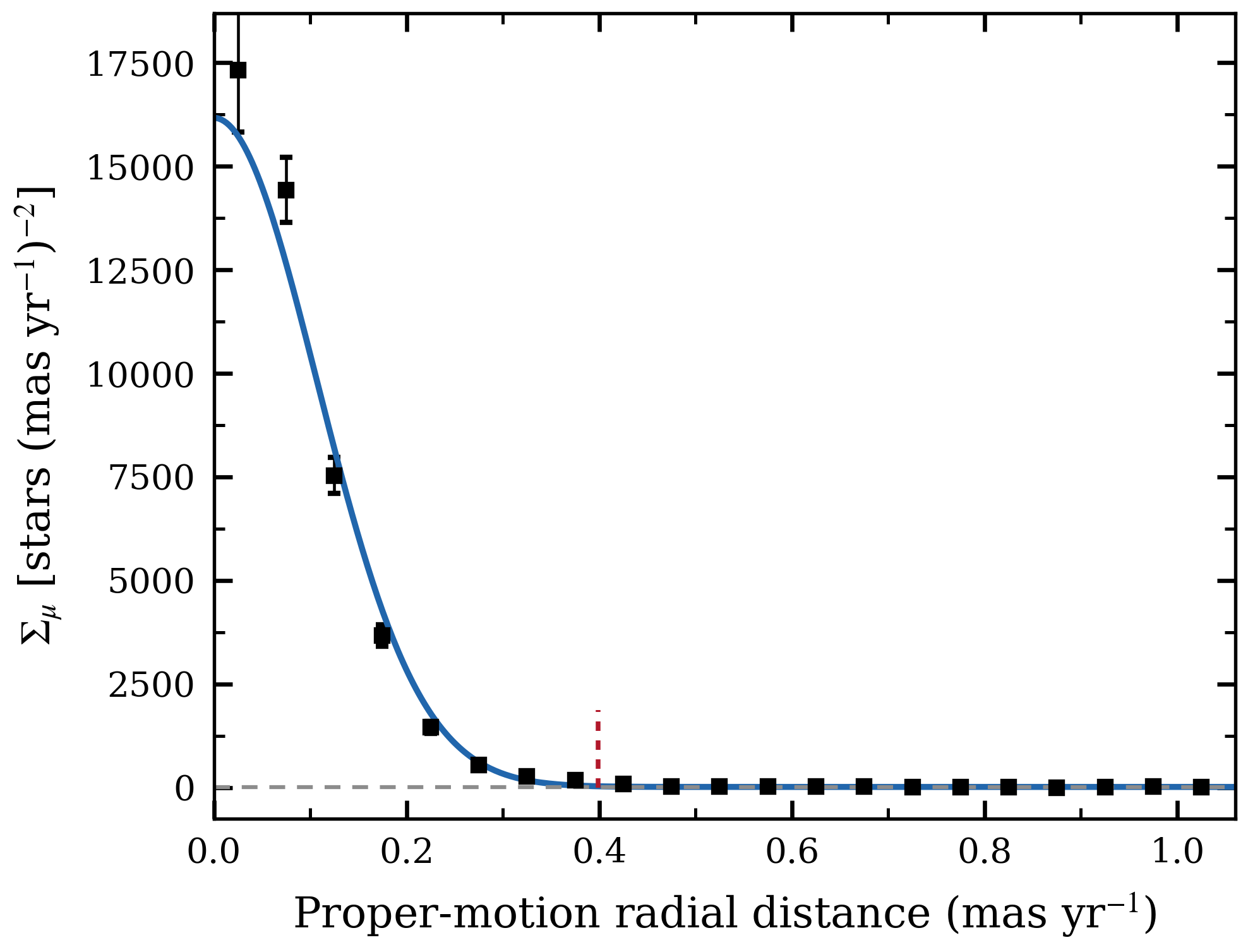}
\includegraphics[width=4.25cm, height=4.25cm]{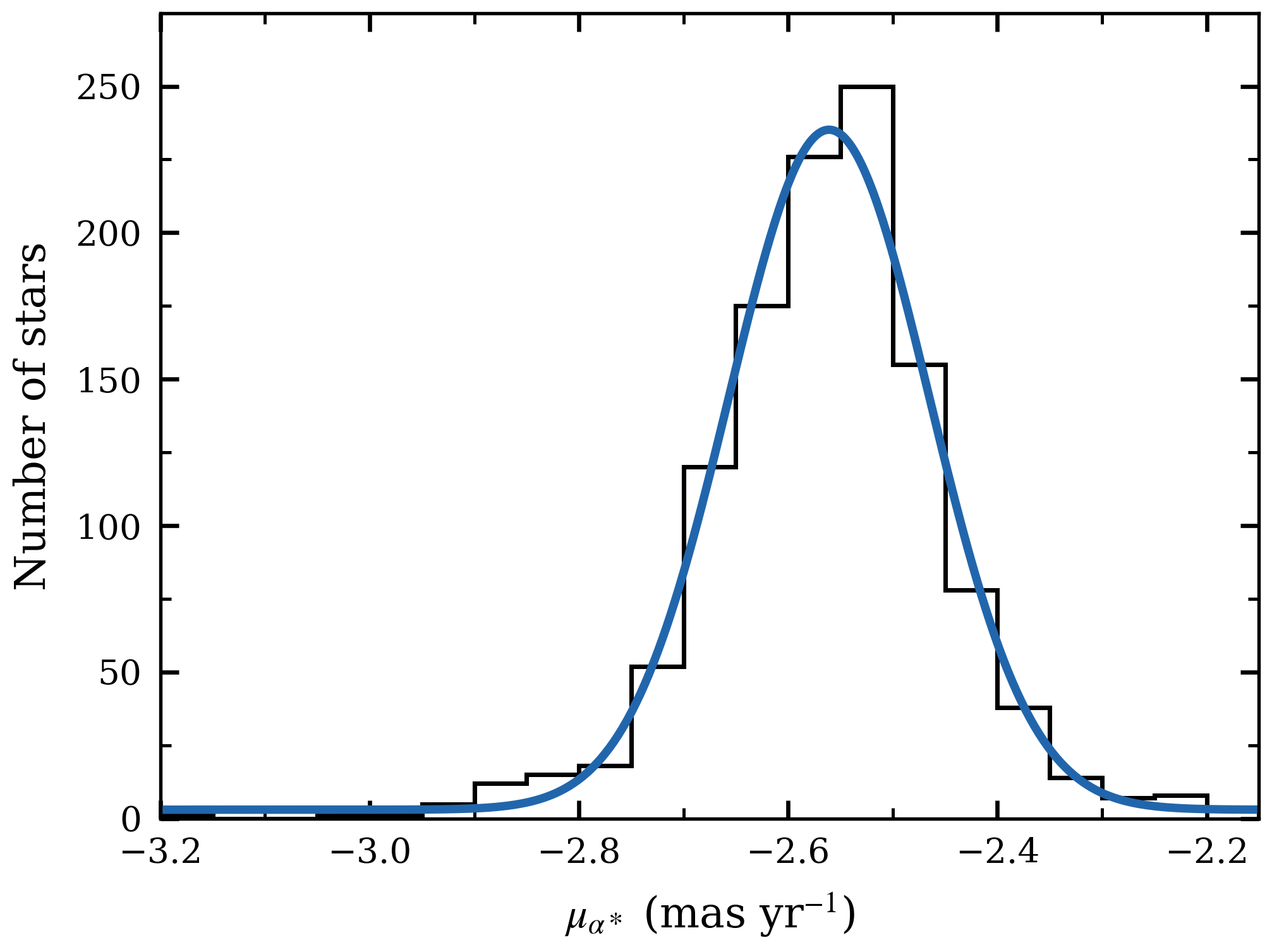}
\includegraphics[width=4.25cm, height=4.25cm]{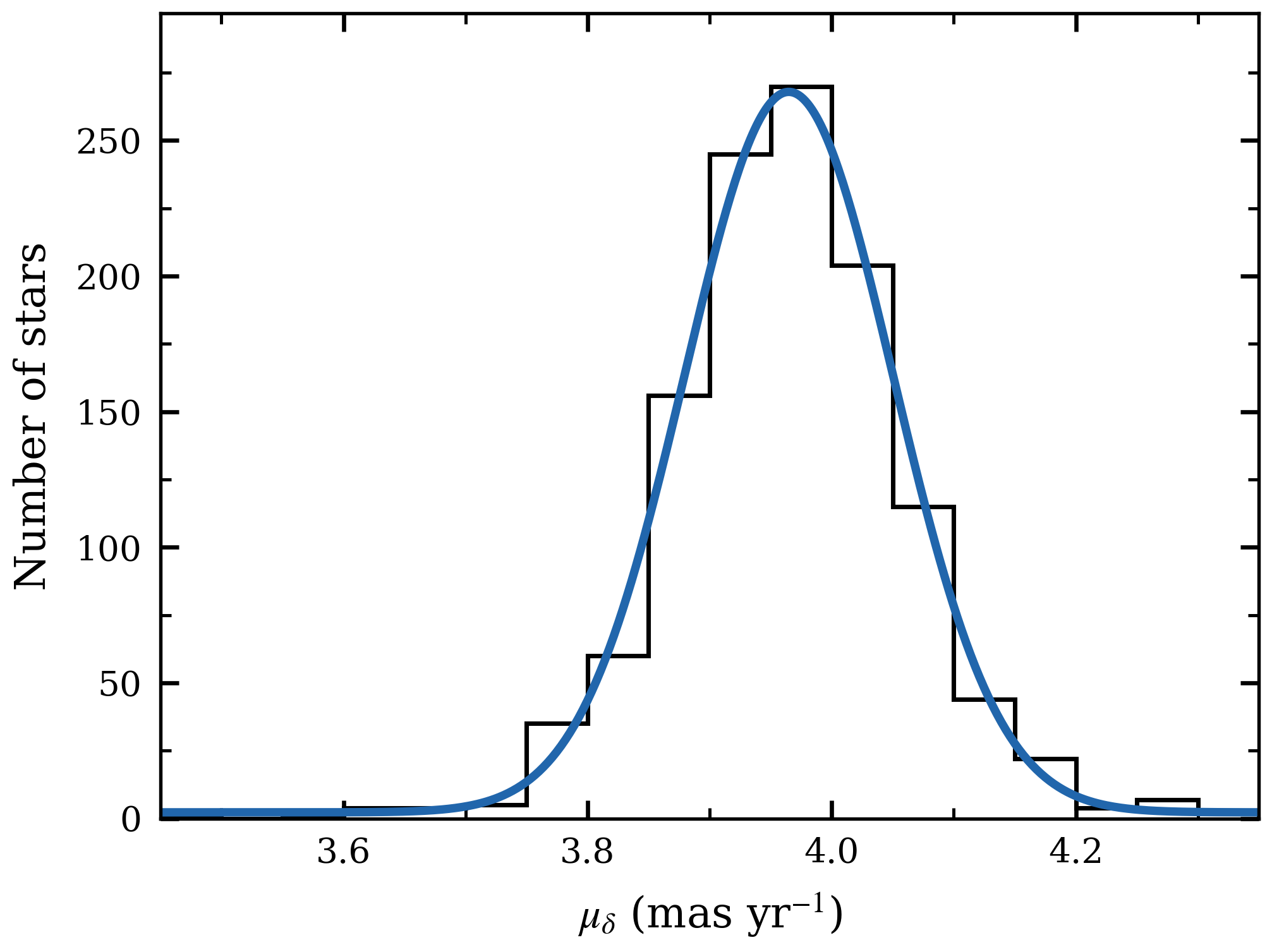}
\includegraphics[width=4.25cm, height=4.25cm]{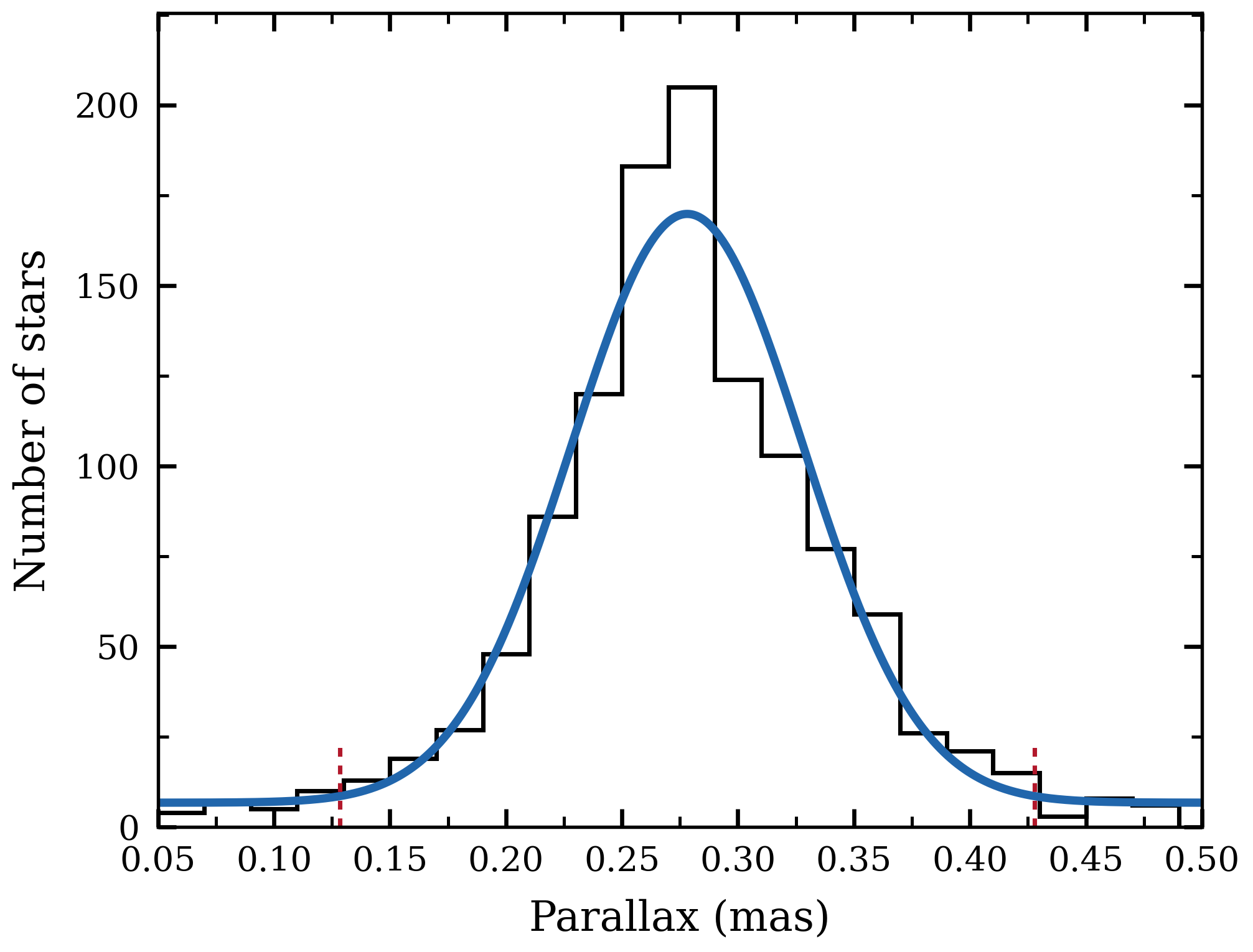}
\includegraphics[width=4.25cm, height=4.25cm]{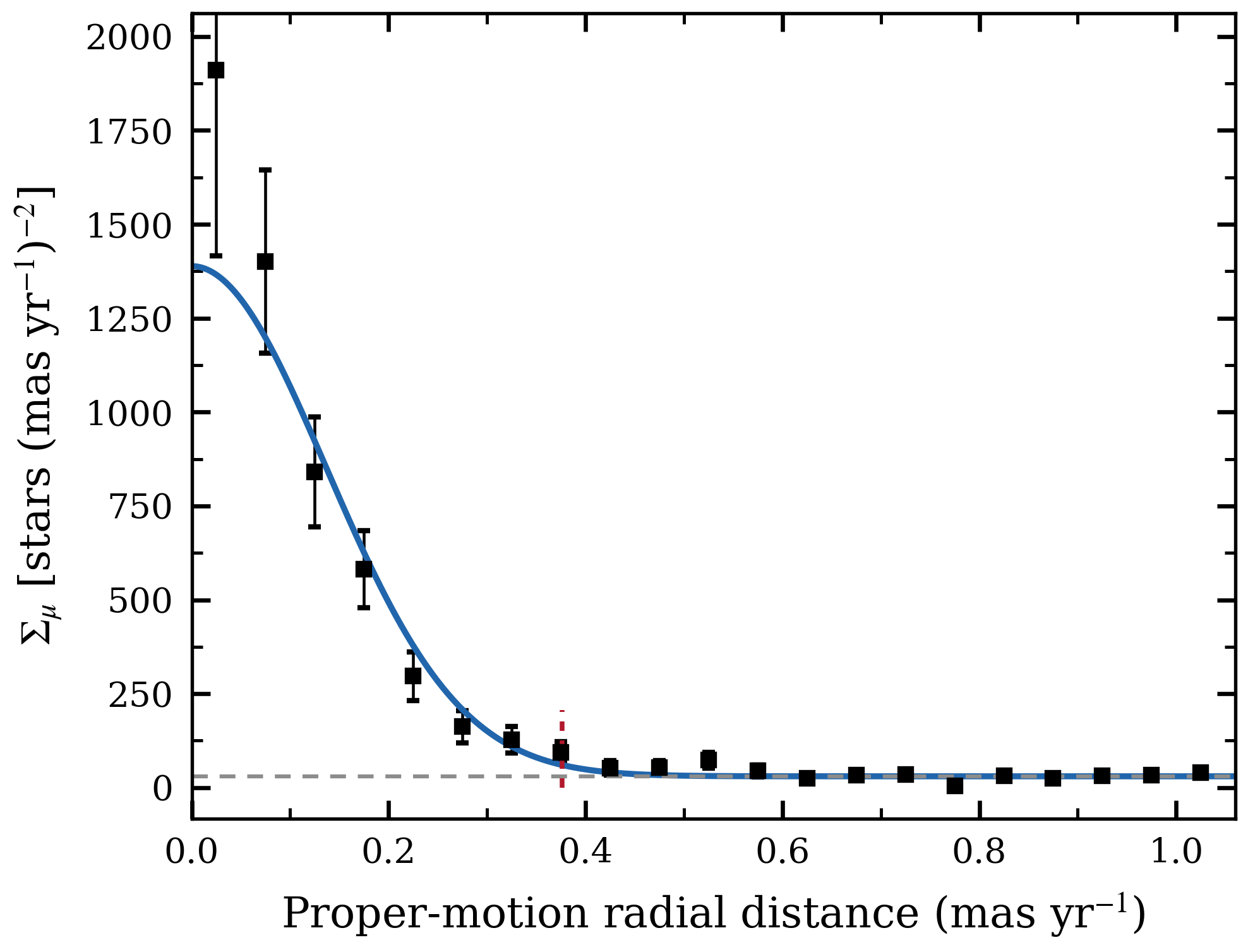}
\includegraphics[width=4.25cm, height=4.25cm]{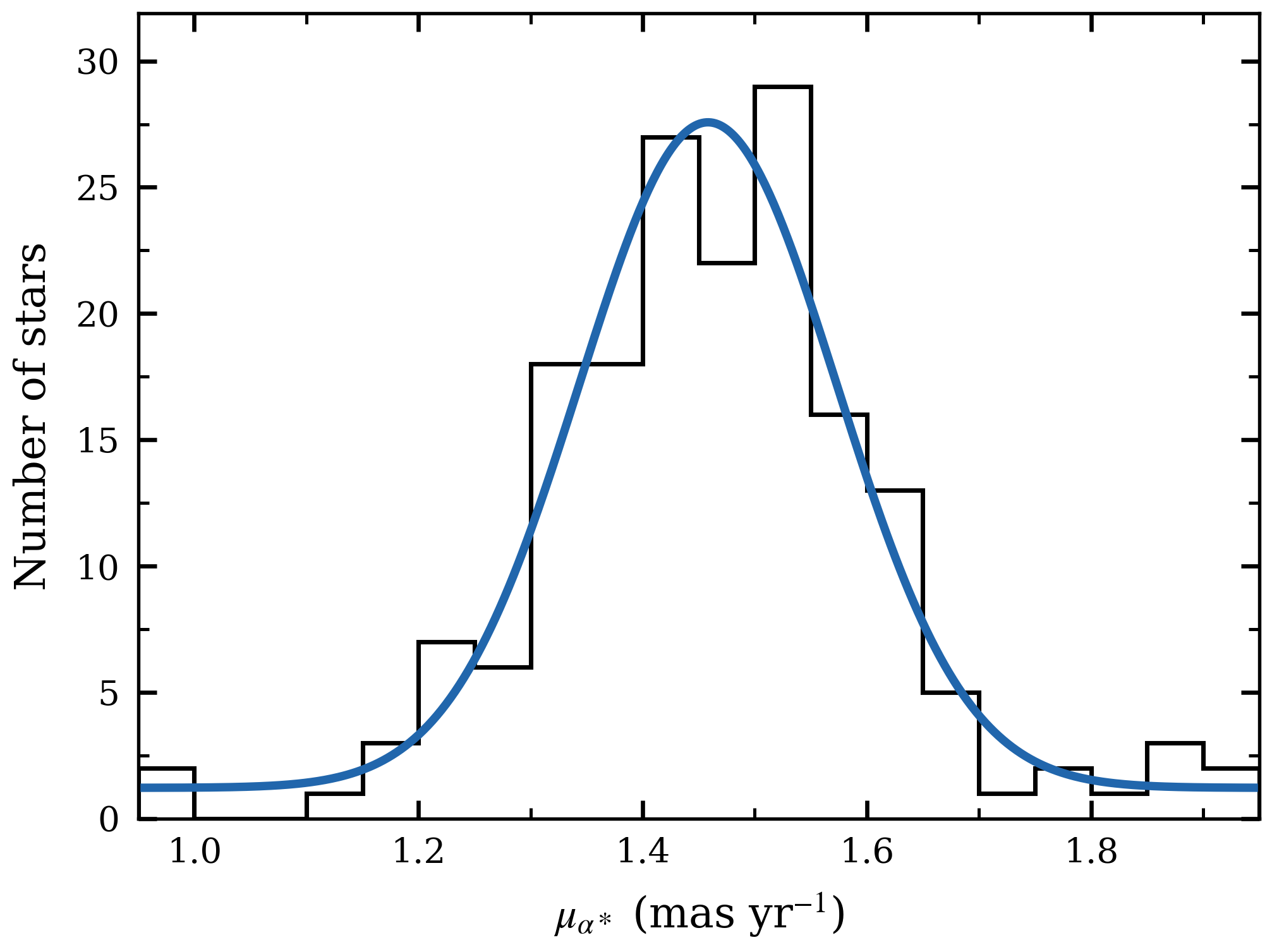}
\includegraphics[width=4.25cm, height=4.25cm]{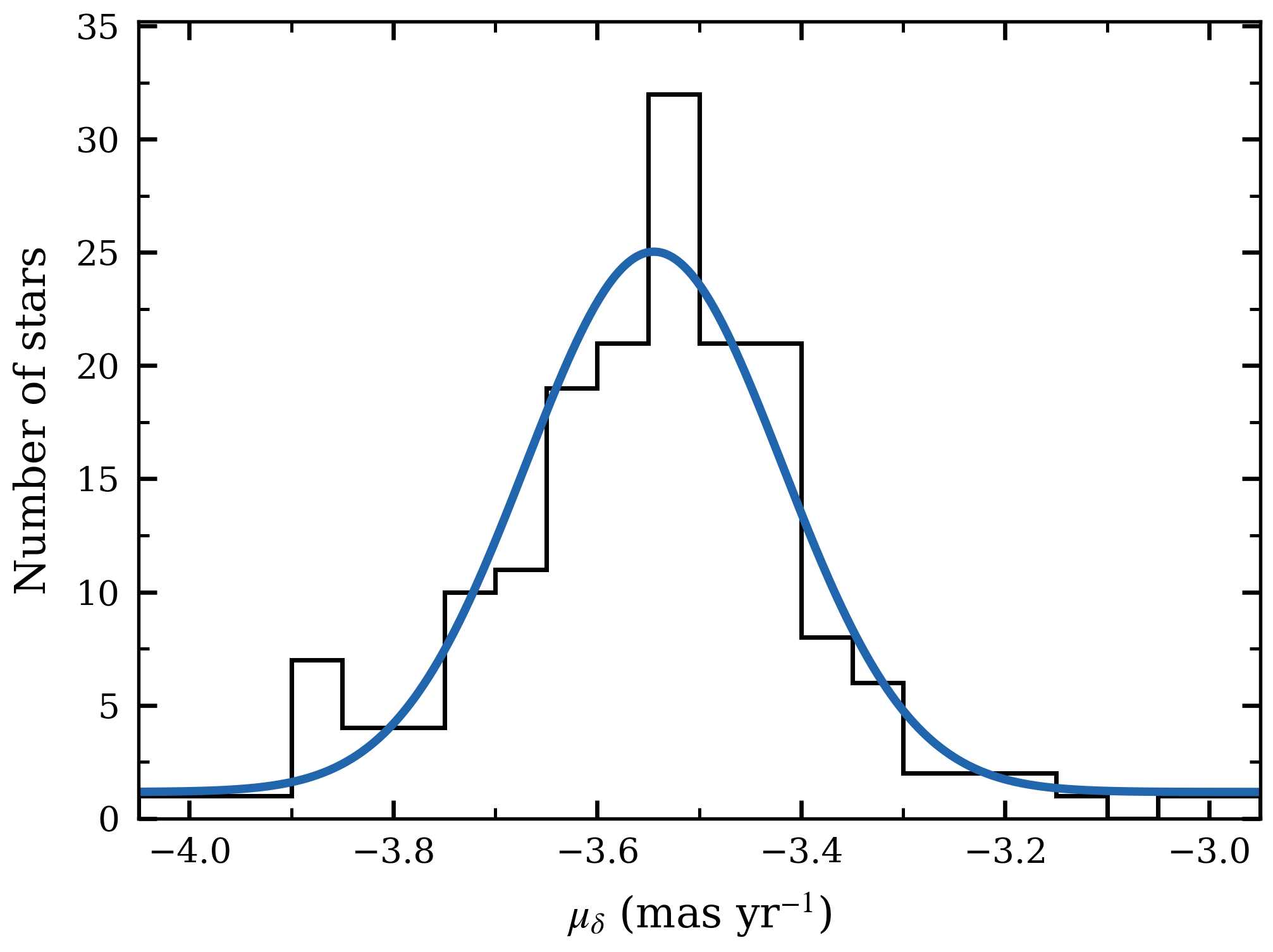}
\includegraphics[width=4.25cm, height=4.25cm]{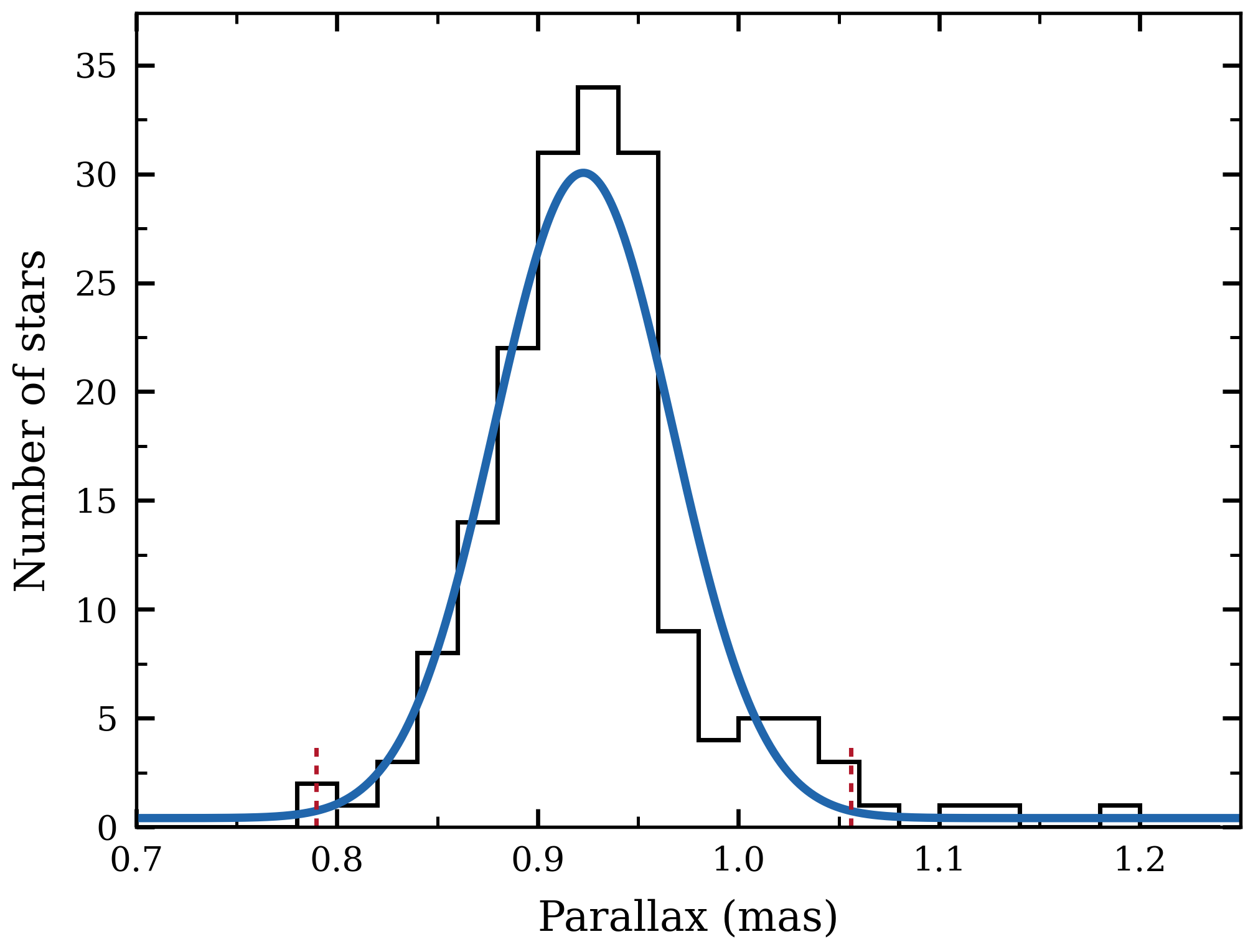}
\caption{
Left panels: Area-normalised stellar density $\Sigma_{\mu}$ in concentric annuli of the VPD, as a function of the proper motion radial distance $R_{\mu}$ from the adopted cluster centre, defined in equation~\ref{eq:pm_radial_distance}. Filled squares are the observed counts with Poisson uncertainties, and the blue curve is the two-component fit of equation~\ref{eq:pm_density_model}, the sum of a Gaussian cluster term and a constant field term $\Sigma_{\rm f}$ (horizontal dashed line). The vertical dashed line marks the radius at which the two components are equal; it is quoted as a descriptive scale of the cluster kinematic locus and is not used as a membership criterion.
Middle panels: Distribution of $\mu_{\alpha*} = \mu_{\alpha}\cos\delta$ and $\mu_{\delta}$ for the cluster members in bins of 0.05~mas\,yr$^{-1}$, with the fitted Gaussian shown as a blue continuous line.
Right panels: Parallax distribution of the cluster members in bins of 0.02~mas. The blue curve is the fit of a Gaussian profile, and the red dashed lines delimit the $\pm 3 s_{\varpi}$ interval. The top panels are plots of NGC\,2506, and the bottom panels are of NGC\,6709.
}
\label{Fig:kinematic}
\end{figure*}

To identify the cluster overdensity in a quantitative way, we apply a two-dimensional kernel density estimator (KDE) to the proper motion distribution and locate the cluster's proper motion centre, which is illustrated in the leftmost panels of Figure~\ref{Fig:kinematic}. For NGC\,2506 the global KDE peak is found at $(\mu_{\alpha*}, \mu_\delta) \approx (-2.554, +3.933)$ mas yr$^{-1}$. For NGC\,6709 the field dominates the vector-point diagram (VPD), so the global KDE peak coincides with the field population; the cluster instead forms a distinct, offset overdensity, and its centre is taken as the KDE peak of the parallax coherent stars alone, at $(\mu_{\alpha*}, \mu_\delta) \approx (+1.437, -3.569)$ mas yr$^{-1}$.

In the middle panels of Figure~\ref{Fig:kinematic}, we illustrate the proper motion histograms of the adopted members with an explicit Gaussian fitted to each axis in 0.05 mas yr$^{-1}$ bins. The fits give $\mu_{\alpha*} = -2.563 \pm 0.084$ and $\mu_\delta = +3.965 \pm 0.098$ mas yr$^{-1}$ for NGC\,2506, and $\mu_{\alpha*} = +1.466 \pm 0.153$ and $\mu_\delta = -3.547 \pm 0.158$ mas yr$^{-1}$ for NGC\,6709. The quoted uncertainties are the fitted intrinsic Gaussian widths after deconvolution of the per star measurement errors. These centres reproduce the adopted literature centres to better than 0.01 mas yr$^{-1}$ for NGC\,2506 and 0.06 mas yr$^{-1}$ for NGC\,6709. For NGC\,2506, \cite{Hunt_2023A&A...673A.114H} yields $(-2.561,	3.965)$ mas yr$^{-1}$ using \textit{Gaia} DR3, while using \textit{Gaia} DR2, \cite{2020A&A...640A...1C} lists $(-2.571,	3.912)$ mas yr$^{-1}$ and \citet{Rangwal_2019} lists $(-2.57, +3.92)$ mas yr$^{-1}$. For NGC\,6709, \cite{Hunt_2023A&A...673A.114H} yields $(+1.445,	-3.539)$ mas yr$^{-1}$ using \textit{Gaia} DR3, while \cite{2020A&A...640A...1C} lists $(+1.414,	-3.532)$ mas yr$^{-1}$ from \textit{Gaia} DR2. Our results thus agree closely with these \textit{Gaia}-based determinations.
%
%
\subsection{Parallax Distribution}\label{sec:parallax}
The parallaxes, $\varpi$, of the confirmed members are shown in the rightmost panels of Figure~\ref{Fig:kinematic}, in bins of 0.02 mas. We retain only stars with $\epsilon_\varpi < 0.2$ mas to ensure good data quality. A Gaussian profile fitted to each distribution gives $(\varpi_{\rm c}, s_\varpi) = (0.278, 0.050)$ mas for NGC\,2506 and $(0.923, 0.044)$ mas for NGC\,6709, and the red dashed lines mark the corresponding $\pm 3 s_\varpi$ interval. Here $s_\varpi$ is the observed width of the distribution, not the uncertainty of $\varpi_{\rm c}$. After the zero-point correction \citep{2021A&A...649A...4L}, the inverse-variance weighted mean parallaxes of the members are $\langle\varpi\rangle = 0.318\pm0.010$\,mas for NGC\,2506 and $0.958\pm0.011$\,mas for NGC\,6709. These uncertainties refer to the mean parallax. They include the statistical error (0.0013 for NGC\,2506 and 0.0024\,mas for NGC\,6709) and the \textit{Gaia} systematic error of 10.3\,$\mu$as \citep{2021A&A...649A..13M}.

The cluster distances were obtained from the geometric distances, $r_{\rm geo}$, of the members in the \textit{Gaia} DR3 distance catalogue of \citet{Bailer-Jones_2021_gaia_dist}. These distances are inferred with a Bayesian approach from zero-point-corrected parallaxes, rather than by direct parallax inversion. We adopt the median of $r_{\rm geo}$ over all members as the cluster distance. The median is preferred to the mean because the individual distance distributions are asymmetric, which skews the mean towards larger distances. It is preferred to an inverse-variance weighted mean because the individual uncertainties grow with the distance itself, which biases a weighted mean towards smaller distances. The medians are 3.20\,kpc for the 1173 members of NGC\,2506 and 1.046\,kpc for the 169 members of NGC\,6709. The uncertainty of the cluster distance has two components, which we combine in quadrature. The first is the statistical uncertainty of the median, obtained from 3000 bootstrap re-samplings of the members as 0.015 and 0.005\,kpc for NGC\,2506 and NGC\,6709, respectively. The second arises because the \textit{Gaia} DR3 parallaxes of stars that are close together on the sky share a correlated systematic error of 10.3\,$\mu$as \citep{2021A&A...649A..13M}, which does not average out \citep[see also,][]{2021MNRAS.505.5978V}. Because the \citet{Bailer-Jones_2021_gaia_dist} distances are derived from these parallaxes, the same floor applies to them. At the distance of NGC\,2506, it corresponds to $\pm0.105$\,kpc and dominates the error budget. The final distance for NGC\,2506 is found to be $d = 3.20\pm0.11\,$\,kpc, which corresponds to $(m-M)_0 = 12.52\pm0.07$\,mag. From the 169 members of NGC\,6709, the same procedure gives $d = 1.05\pm0.01\,$\,kpc corresponds to $(m-M)_0 = 10.10\pm0.03$\,mag.

Recent \textit{Gaia}-based analyses determined the distance to NGC\,2506  in the range 3.17$-$3.19 kpc \citep{2020A&A...633A..99C, Hunt_2023A&A...673A.114H}, where the authors used a maximum likelihood approach rather than direct inversion, while isochrone fitting to the \textit{Gaia}  CMD estimated the distance to be slightly higher, 3.23$-$3.25 kpc  \citep{Dias_2021_isochrone_fit, Li_2025_OC_parameters_mass_function,  Carrasco-Varela_2025_isochrone_bss}. Our distance of $3.20\pm0.11$\,kpc for NGC\,2506 agrees with these literature values within $1\sigma$. However, \citet{2020MNRAS.499.1312K} derived a slightly smaller distance of $3.101 \pm 0.017$ kpc for this cluster from eclipsing-binary and isochrone analysis. The distance of $1.05\pm0.01$\,kpc for NGC\,6709 is also in good agreement with the literature value of 1.04 kpc from \cite{2020A&A...640A...1C} and 1.03 kpc from \cite{Hunt_2023A&A...673A.114H}. \cite{2019A&A...623A.108B} fit an isochrone to the \textit{Gaia}-DR2 CMD using the Bayesian tool BASE-9 to estimate the distance as 1.09 kpc, which is somewhat higher than the present estimate.
%
\begin{figure*}
\centering
\includegraphics[width=7.5cm, height=7.5cm]{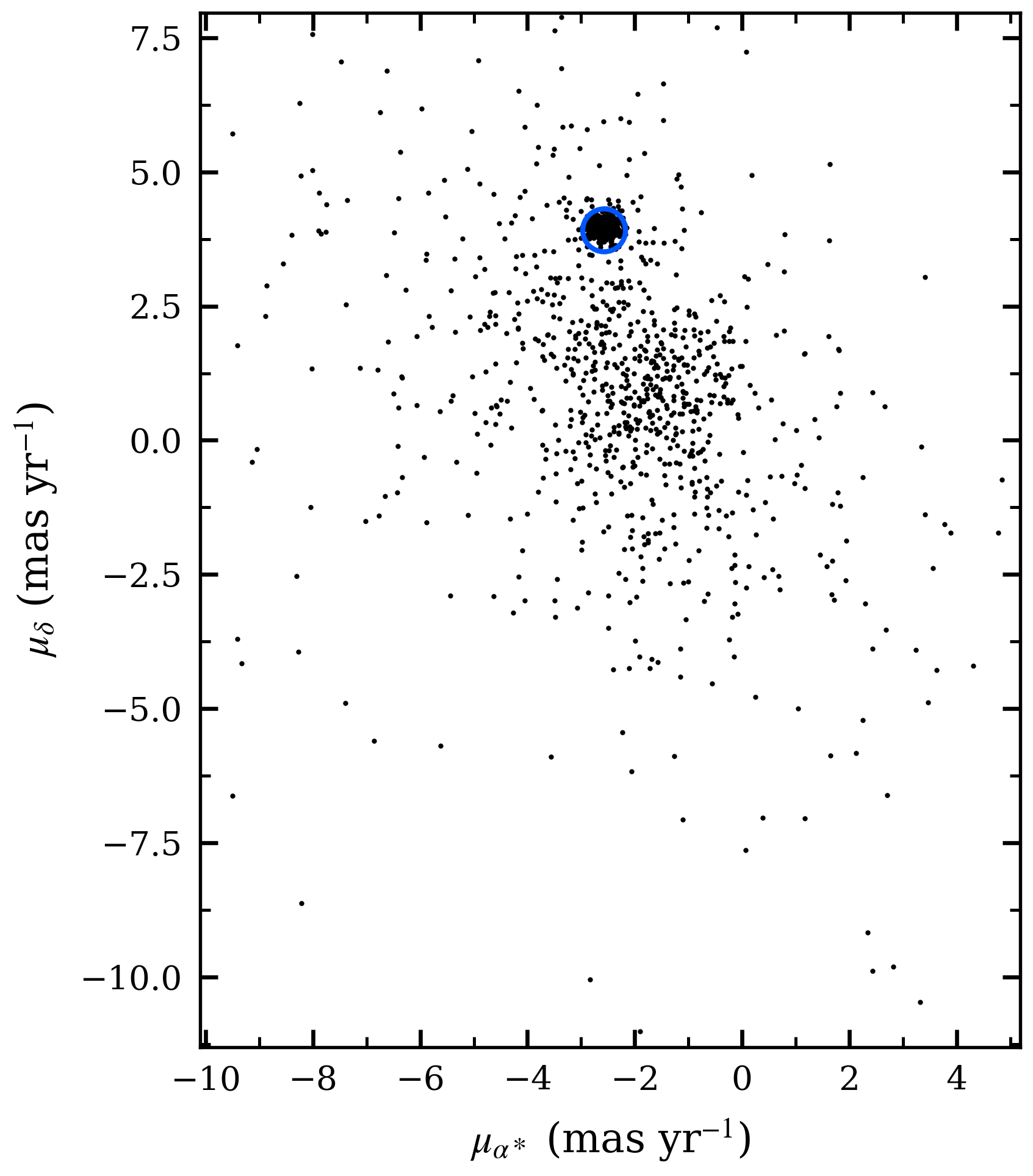}
\hspace{1.0cm}
\includegraphics[width=7.5cm, height=7.5cm]{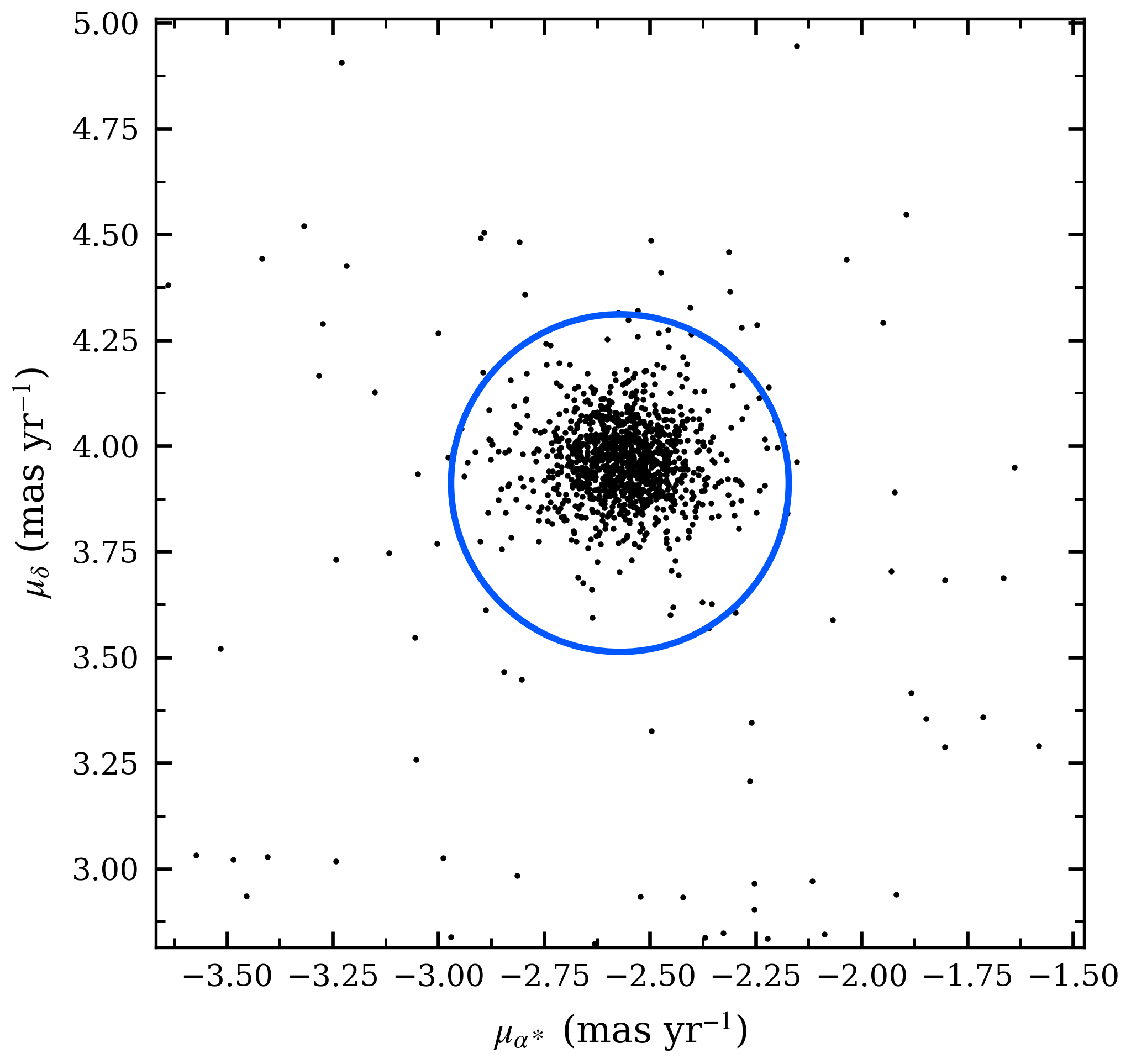}
\hspace{1.0cm}
\includegraphics[width=7.5cm, height=7.5cm]{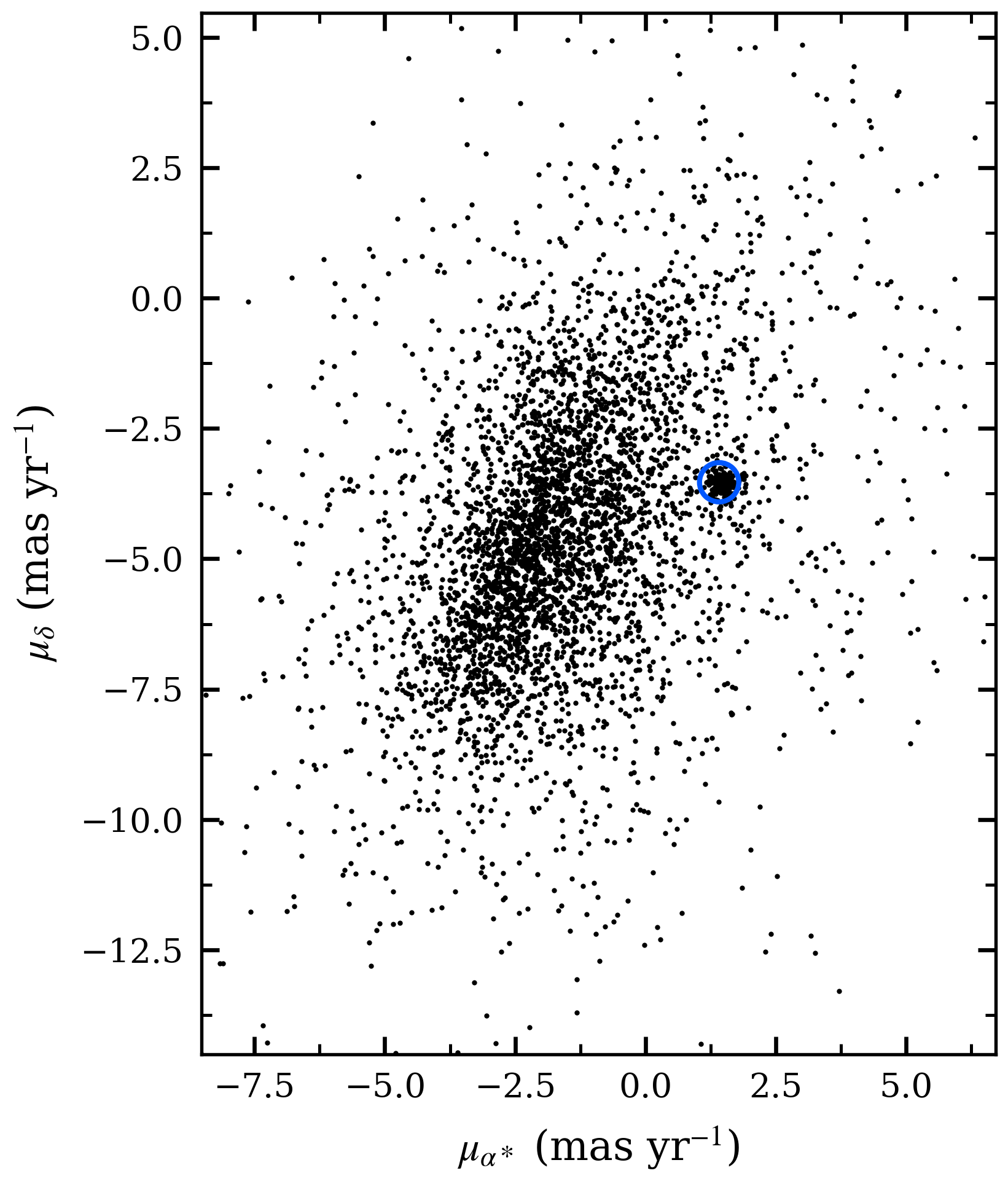}
\hspace{1.0cm}
\includegraphics[width=7.5cm, height=7.5cm]{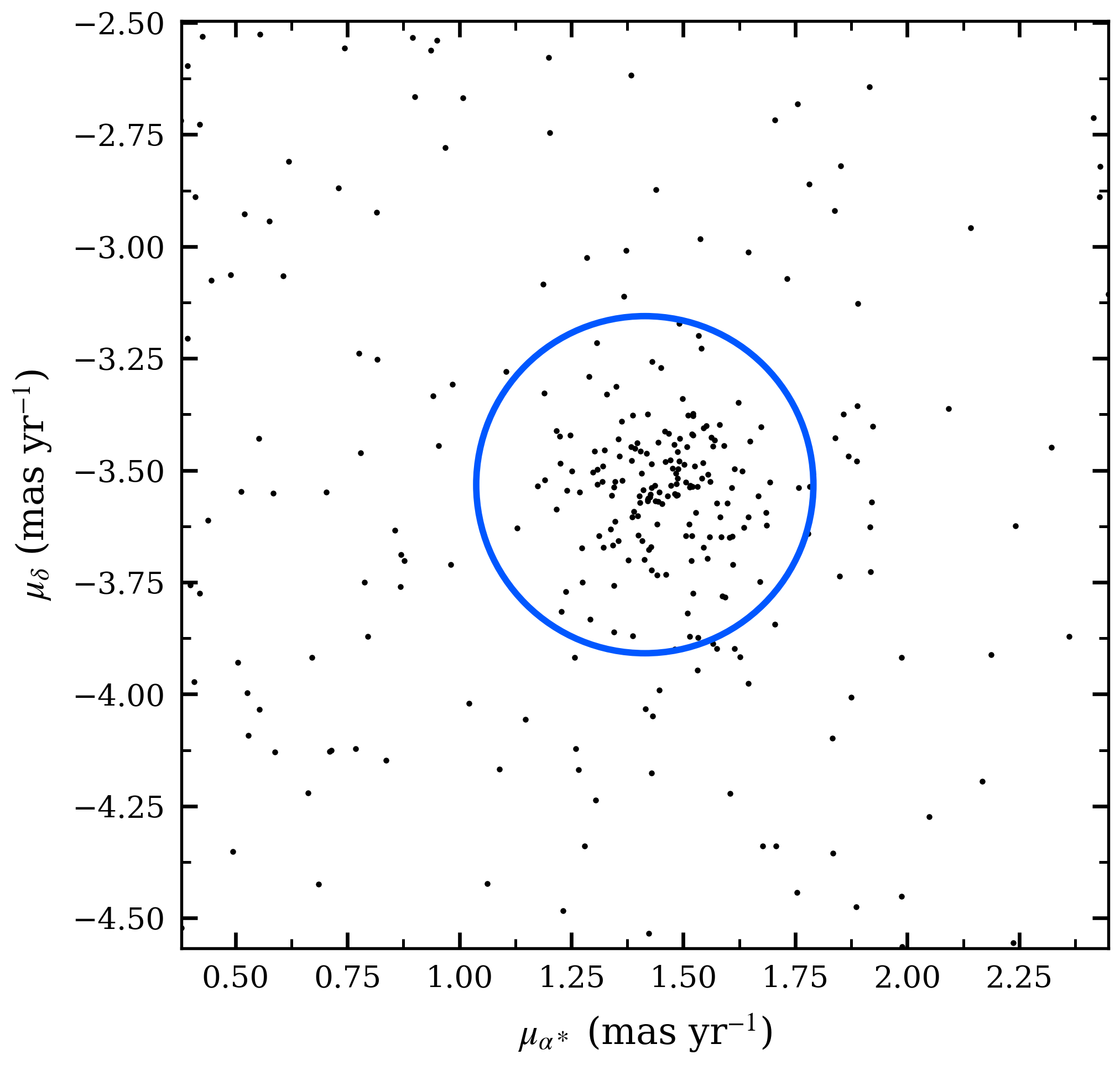}
\caption{Left panels: VPDs in the field of the clusters. Right panels: Zoomed view of the central regions. The blue circles mark the radius at which the fitted cluster and field components of equation~\ref{eq:pm_density_model} have equal density, $0.40$ and $0.38$~mas\,yr$^{-1}$ respectively; they indicate the scale of the cluster kinematic locus and are not membership boundaries. The top panels show NGC\,2506, and the bottom panels show NGC\,6709.}
\label{fig:vpd}
\end{figure*}
%
\subsection{Membership Probabilities}\label{sec:membership}
We used \textit{Gaia} DR3 proper motions and parallaxes to identify probable members of NGC\,2506 and NGC\,6709. For each star, we calculated the radial distance from the adopted cluster motion,
\begin{equation}
 R_\mu=\left[(\mu_{\alpha *}-\mu_{\alpha *,\rm c})^2+
 (\mu_\delta-\mu_{\delta,\rm c})^2\right]^{1/2}.
 \label{eq:pm_radial_distance}
\end{equation}
The area-normalized stellar density in concentric VPD annuli is shown in the leftmost panels of Figure~\ref{Fig:kinematic} and is well described by
\begin{equation}
 \Sigma_\mu(R)=\Sigma_0\exp\left(-\frac{R^2}{2s_\mu^2}\right)+\Sigma_{\rm f},
 \label{eq:pm_density_model}
\end{equation}
where the two terms describe the cluster and field populations. The radius at which the two components are equal is $R_{\mu,\rm cut}=0.40$ and $0.38~\mathrm{mas\,yr^{-1}}$ for NGC\,2506 and NGC\,6709 respectively. We quote these radii, drawn in Figure~\ref{fig:vpd}, as a descriptive scale of the cluster kinematic locus; they are not used as a sole membership criterion.
 
Membership probabilities follow the parametric formulation of \citet{1998A&AS..133..387B},
\begin{equation}
 P_{i}=\frac{n_{\rm c}\phi_{{\rm c},i}}{n_{\rm c}\phi_{{\rm c},i}+(1-n_{\rm c})\phi_{{\rm f},i}},
 \label{eq:pm_probability}
\end{equation}
where $\phi_{\rm c}$ and $\phi_{\rm f}$ are the cluster and field frequency functions and $n_{\rm c}$ is the cluster fraction. Each frequency function is the product of a proper motion term and a parallax term, both convolved with the per star uncertainties,
\begin{equation}
 \phi_i=\phi(\mu_{\alpha*,i},\mu_{\delta,i})\times\phi(\varpi_i).
 \label{eq:freq_product}
\end{equation}
The cluster proper motion term is a bivariate Gaussian centred around our estimated values with intrinsic dispersions $\sigma_{\rm c}$; the field term is a bivariate Gaussian with a free centre, free widths and a free correlation coefficient. The parallax terms are Gaussians with intrinsic dispersions $\sigma_\varpi$. Deconvolving the per-star parallax uncertainties gives intrinsic dispersions of $\sigma_\varpi = 0.029$ and 0.024\,mas for NGC\,2506 and NGC\,6709, respectively, and these values enter the parallax terms of the frequency functions.
 
All mixture parameters are obtained from a single maximum-likelihood fit to the full sample. Estimating $\sigma_{\rm c}$ from the stars inside $R_{\mu,\rm cut}$, the field model from those outside it, and $n_{\rm c}$ from the in-circle fraction would make all three conditional on a radius that is itself derived from the density profile. Since the cluster and field components overlap, that split is not clean, and the resulting $\sigma_{\rm c}$ is biased towards the core. Fitting jointly removes the dependence on $R_{\mu,\rm cut}$ and makes the width entering $\phi_{\rm c}$ the width of the population that $\phi_{\rm c}$ describes. Folding the parallax into the frequency functions rather than imposing a fixed $\pm3s_\varpi$ window has the same motivation: a star with a well measured parallax at the cluster value can compensate a modest proper motion offset, and the reverse, instead of being rejected by whichever criterion it fails first. The fit gives $\sigma_{\rm c}=(0.084,0.098)~\mathrm{mas\,yr^{-1}}$ with $n_{\rm c}=0.564$ for NGC\,2506, and $\sigma_{\rm c}=(0.153,0.158)~\mathrm{mas\,yr^{-1}}$ with $n_{\rm c}=0.040$ for NGC\,6709. 

Membership is determined in two steps. First, only stars with $\epsilon_\varpi<0.2$\,mas enter the mixture-model fit, since poorer astrometry cannot constrain membership. Stars with larger parallax errors receive no membership probability and are treated as field stars. Second, a star in the fitted sample is classified as a cluster member if $P_i\geq0.50$, otherwise considered as a field star. The threshold $P_i=0.5$ is the point at which, under the fitted model, a star is more likely to belong to the cluster than to the field. This criterion yields 1173 members in NGC\,2506 and 169 in NGC\,6709. It is worth noting that though the formal threshold is 0.5, but most of the members have much higher probabilities, 1154 of the 1173 members of NGC\,2506 (98\%) and 156 of the 169 members of NGC\,6709 (92\%) have $P_i\geq0.9$. The member catalogues are therefore not much sensitive to the exact choice of threshold. The sum of $1-P_i$ over the members gives the expected number of field stars among them: 7.9 (0.7\%) for NGC\,2506 and 5.1 (3.0\%) for NGC\,6709. The higher value for NGC\,6709 reflects its much smaller cluster fraction.
 
As an external check on the membership determination, we compared our cluster members with \textit{Gaia}-based catalogs \citep{2020A&A...633A..99C,Perren_2023_Unified_cluster_catalog,Hunt_2023A&A...673A.114H}. For NGC\,2506, we found 1170 (99.7\%) matches with \cite{Perren_2023_Unified_cluster_catalog}, 1158 (98.7\%) matches with \cite{Hunt_2023A&A...673A.114H}, and 1084 (92.4\%) with \cite{2020A&A...633A..99C}. For NGC\,6709, we found 168 (99.4\%) matches with \cite{Perren_2023_Unified_cluster_catalog}, 166 (98.2\%) matches with \cite{Hunt_2023A&A...673A.114H}, and 138 (81.7\%) with \cite{2020A&A...633A..99C}. The relatively lower number of matches with \cite{2020A&A...633A..99C} is because the authors restricted their analysis to $G \leq 18$ mag and used \textit{Gaia}~DR2, whereas the other two studies used \textit{Gaia}~DR3 and did not apply any such cut-off criterion. The parameters obtained for the clusters NGC\,2506 and NGC\,6709 in the present study are summarized in Table~\ref{tab:parameters}.
\begin{table}
\caption{Summary of the parameters obtained for the clusters NGC\,2506 and NGC\,6709.}
\label{tab:parameters}
\begin{tabular}{ll}
\hline
Parameter & Value \\
\hline
\multicolumn{2}{l}{\textbf{NGC\,2506}} \\
Members                        & 1173 \\
Mean parallax, $\langle\varpi\rangle$          & $0.318\pm0.010$ mas \\
Parallax dispersion, $s_\varpi$                & 0.050 mas \\
Distance                       & $3.20 \pm 0.11$ kpc \\
Mean proper motion $(\mu_{\alpha*},\mu_\delta)$ & $(-2.563, +3.965)$ mas yr$^{-1}$ \\
$(m-M)_0$                      & 12.52$\pm$0.07 mag \\
Age                            & $2.1 \pm 0.1$ Gyr \\
\hline
\multicolumn{2}{l}{\textbf{NGC\,6709}} \\
Members                        & 169 \\
Mean parallax, $\langle\varpi\rangle$            & $0.958\pm0.011$ mas \\
Parallax dispersion, $s_\varpi$                  & 0.044 mas \\
Distance                       & $1.05 \pm 0.01 $ kpc \\
Mean proper motion $(\mu_{\alpha*},\mu_\delta)$ & $(+1.466, -3.547)$ mas yr$^{-1}$ \\
$(m-M)_0$                      & 10.10$\pm$0.03 mag \\
Age                            & 200 Myr \\
\hline
\end{tabular}
\end{table}
\subsection{Cross-Matching with the Variable-Star Sample}\label{sec:crossmatch}
The variable stars were cross-matched with the membership catalogue using the \textit{Gaia} DR3 source identifier. Each variable was classified with the same two-step criterion described in the previous section. Its membership probability and class (M or F) are listed in Tables~\ref{tab:ngc2506_varcat} and \ref{tab:ngc6709_varcat}. All member variables have $P_{\rm mem}\geq0.90$ in NGC\,2506 and 0.968 in NGC\,6709. In NGC\,2506, 48 of the 64 variables are members and 16 are field stars. In NGC\,6709, 8 of the 78 variables are members and 70 are field stars. The much higher field star fraction in NGC\,6709 is consistent with its lower Galactic latitude and heavier field contamination.
\section{Colour-Magnitude Diagram}\label{sec:cmd}
The \textit{Gaia} DR3 photometry provides an independent astrophysical check on the membership classification developed in Section~\ref{sec:membership}. We construct the colour-magnitude diagram (CMD) of the full observed field in the ($G_{\rm BP}-G_{\rm RP}$) versus $M_G$ plane, where the absolute $G$-band magnitude is computed from the \textit{Gaia} $G$ magnitude and the \textit{Gaia} parallax under the standard distance modulus relation. The \textit{Gaia} photometry was corrected using
\begin{equation}
 \begin{aligned}
 (G_{\rm BP}-G_{\rm RP})_0 &= (G_{\rm BP}-G_{\rm RP})-1.28E(B-V),\\
 G_0 &= G-2.45E(B-V),\\
 M_{G,0} &= G_0-(m-M)_0,
 \end{aligned}
 \label{eq:common_distance_cmd}
\end{equation}
following \citet{2019ApJ...877..116W}. On the CMDs, we aim to overlay the detected variable stars to understand their evolutionary stages.

%
\begin{figure*}
\centering
\includegraphics[width=\columnwidth]{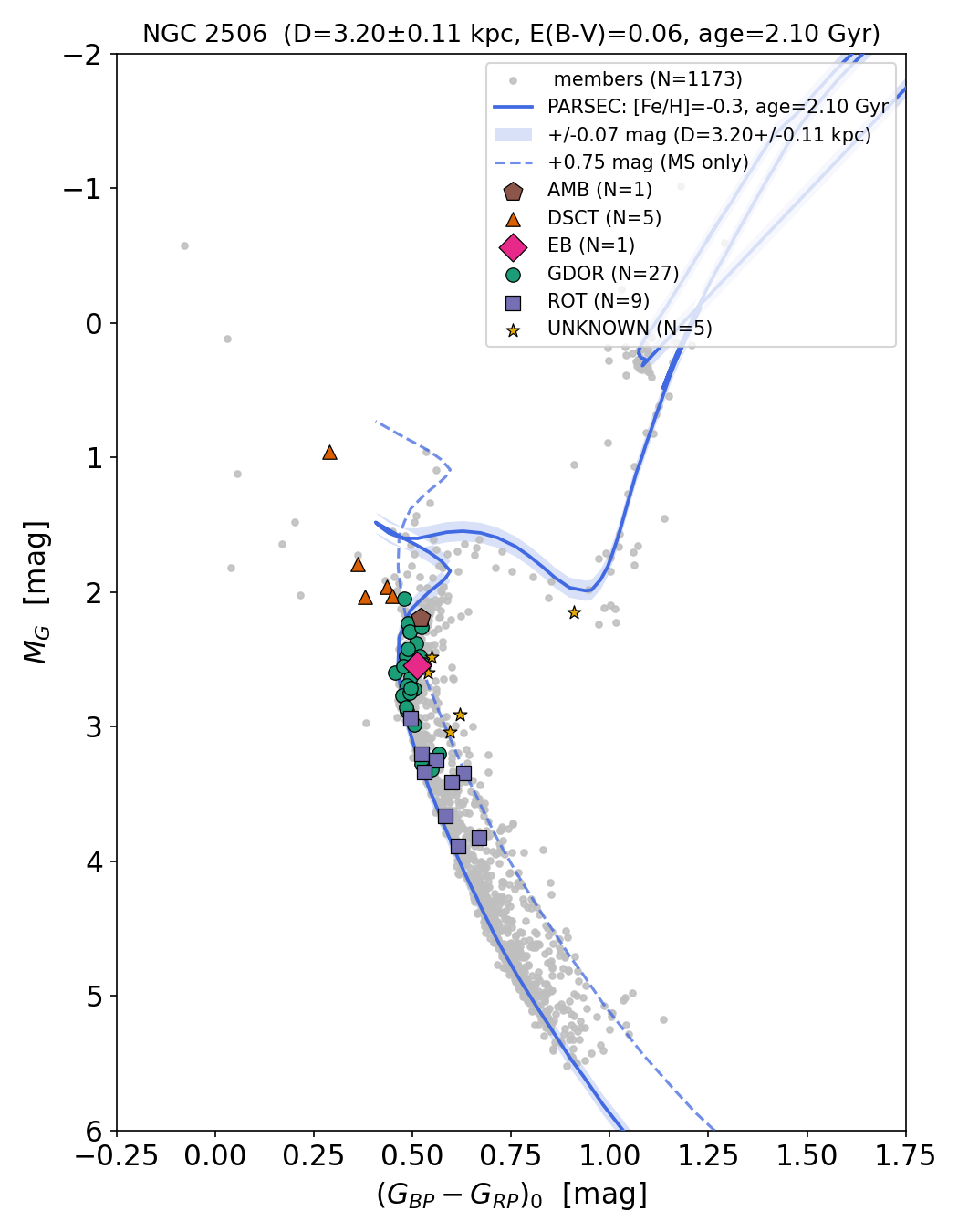}
\includegraphics[width=\columnwidth]{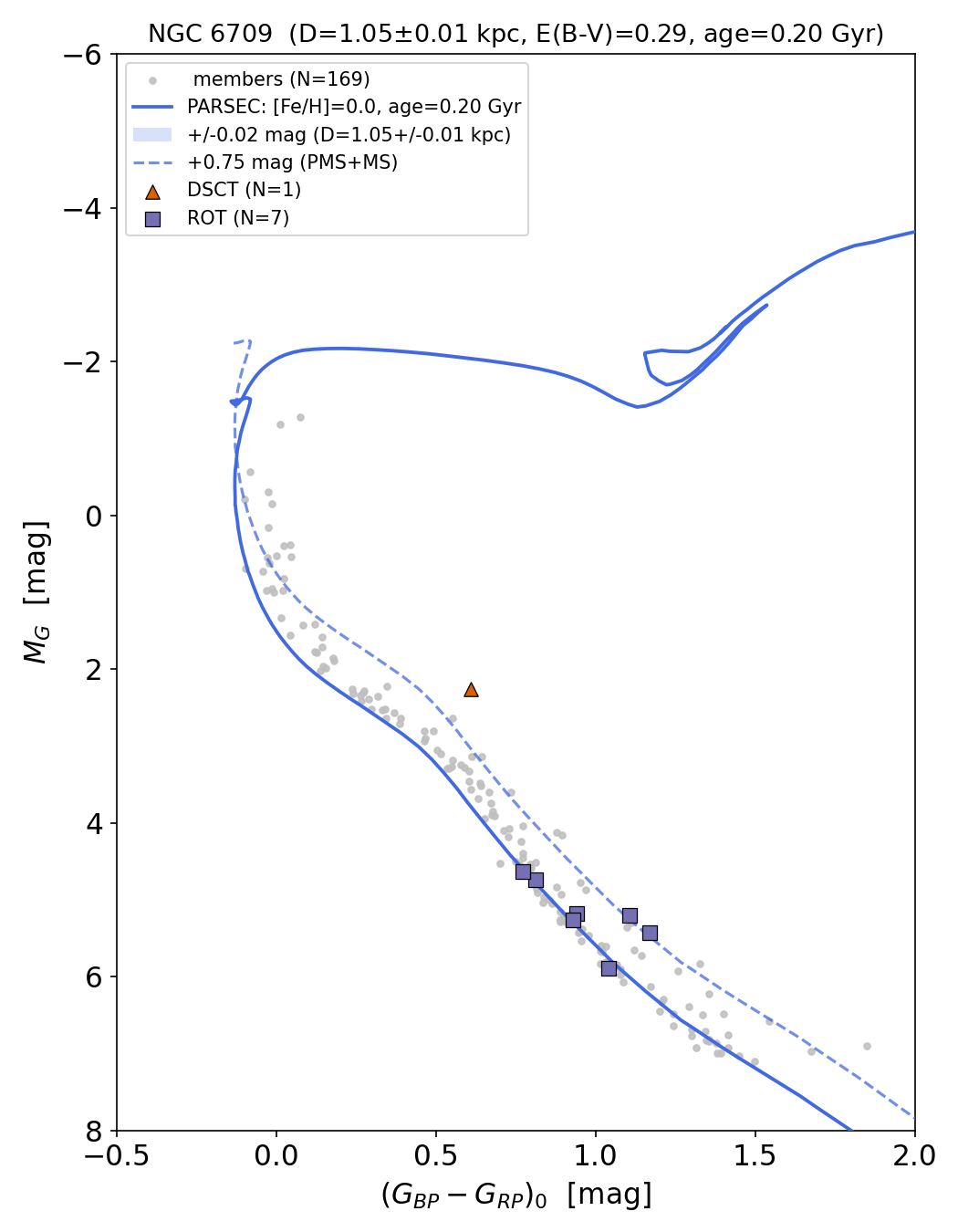}
\caption{Left panel: Extinction-corrected colour--magnitude diagram of the confirmed cluster members of NGC\,2506 in the $(G_{\rm BP} - G_{\rm RP})_0$ versus $M_{G,0}$ plane, obtained from equation~\ref{eq:common_distance_cmd} with $E(B-V) = 0.06$ mag and $(m-M)_0 = 12.52$ mag. The blue curve is a PARSEC isochrone for $\log t = 9.32$ (2.1 Gyr) at $\mathrm{[Fe/H]} = -0.3$, while the blue dashed line corresponds to an equal-mass binary sequence for main-sequence stars. The blue shaded line shows the uncertainty in the distance modulus. Right panel: Same for the cluster NGC\,6709 with $E(B-V) = 0.29$ mag and $(m-M)_0 = 10.11$ mag, with PARSEC isochrone $\log t = 8.30$ (200 Myr, blue) at solar composition.}
\label{fig:cmd}
\end{figure*}
%
\subsection{NGC\,2506}\label{sec:cmd2506}
For NGC\,2506, we adopted $E(B-V) = 0.06$ mag based on recent isochrones based analyses on cluster CMD \citep{Rangwal_2019}, which closely matches with other isochrone based studies \citep{2020MNRAS.499.1312K, Dias_2021_isochrone_fit, Carrasco-Varela_2025_isochrone_bss, Li_2025_OC_parameters_mass_function}. The adopted value is also consistent with spectroscopic measurements (0.073 mag) of four giant stars by \citet{2004A&A...422..951C} and \citet{2007A&A...465..965A}. $E(B-V)$ values are converted with $A_V = 3.1\,E(B-V)$ \citep{1999PASP..111...63F}, $A_G = 0.79\,A_V$ and $E(BP-RP) = 0.41\,A_V$ following \citet{2019ApJ...877..116W}; that gives $A_G = 0.15$ mag and $E(BP-RP) = 0.076$ mag. We adopt \((m-M)_0=12.52\pm0.07\) mag, corresponding to our estimated distance of $3.20\pm0.11$\,kpc. These values are used in equation~\ref{eq:common_distance_cmd} to de-redden the cluster, correct for distance modulus, and construct the CMD in the absolute magnitude plane. In the left panel of \autoref{fig:cmd}, we have shown the CMD of NGC\,2506 as grey dots in the $(BP-RP)_0$ versus $M_{G,0}$  absolute plane. We overlaid a PARSEC isochrone \citep[blue line;][]{2012MNRAS.427..127B} on the CMD, indicating the cluster age. The blue shaded line corresponds to error in the distance modulus and the dotted blue line represents the equal-mass binary track for main-sequence stars. We adopted an age of \(2.1~\mathrm{Gyr}\) and \([\mathrm{Fe/H}]=-0.3\) dex based on recent analysis on \textit{Gaia}~DR3 CMD \citep{Carrasco-Varela_2025_isochrone_bss}. The used values also match closely with the other recent literature on isochrone based analysis: an age of \(2.09\pm0.14~\mathrm{Gyr}\), \([\mathrm{Fe/H}]=-0.34\pm0.10\) dex by \cite{Rangwal_2019}, an age of \(2.01\pm0.10~\mathrm{Gyr}\), \([\mathrm{Fe/H}]=-0.36\pm0.10\) dex by \cite{2020MNRAS.499.1312K}, an age of \(2.03~\mathrm{Gyr}\), \([\mathrm{Fe/H}]=-0.28\) dex by \cite{Li_2025_OC_parameters_mass_function}, and an age of \(1.94\pm0.03~\mathrm{Gyr}\), \([\mathrm{Fe/H}]=-0.30\) dex by \citet{2025MNRAS.544..271Y}. \citet{Hu_Soubiran_2025} provided \([\mathrm{Fe/H}]=-0.31\pm0.13\) dex leveraging \textit{Gaia} spectrophotometry.

We have overlaid the member variable stars on the cluster CMD in Figure~\ref{fig:cmd} and marked them with different colour and symbols. Among the 48 member variables retained in the final catalogue in NGC\,2506, 27 are classified as $\gamma$ Doradus (GDOR) stars, 9 as rotational (ROT) variables, 5 as $\delta$ Scuti (DSCT) stars, 1 as an eclipsing binary (EB), 1 as an ambiguous (AMB) variable and 5 as UNKNOWN. Four of the member $\delta$ Scuti stars (IDs 150, 154, 730, and 750) correspond to blue straggler pulsators identified by \citet{2007A&A...465..965A}. Of these, IDs 150, 154, and 730 lie most clearly blueward of the cluster turnoff, the classic photometric signature of blue-straggler stars, while 750 and the fifth $\delta$ Sct member (ID 1935; not listed in \citet{2007A&A...465..965A}) sit very close to the turnoff. ID 750 could be a blue straggler in formation, and ID 1935 could be a normal $\delta$ Sct pulsator rather than a blue straggler. The rotational variables lie predominantly below the $\gamma$ Dor locations along the main sequence. The five member variables having IDs 1150, 1353, 1878, 1950, and 1988 could not be assigned to any particular class and are classified as UNKNOWN. Four of these UNKNOWN variables lie above the equal-mass binary isochrones, indicating that they could be equal-mass binaries. However, higher-cadence and multi-band observations are required to confirm their binary nature.
\subsection{NGC\,6709}\label{sec:cmd6709}
For NGC\,6709, we adopt $E(B-V) = 0.29$ mag, which lies within the literature range of 0.23--0.35 mag \citep{1999AJ....117..937S, 2020A&A...640A...1C, Hunt_2023A&A...673A.114H, Li_2025_OC_parameters_mass_function} and matches the value adopted by \citet{2023A&A...673A.119C} from PARSEC isochrone fitting \citep{2012MNRAS.427..127B}. This gives $A_G = 0.711$ mag and $E(BP-RP) = 0.371$ mag. We adopt \((m-M)_0=10.10\pm0.03\) mag, corresponding to our estimated distance of $1.05\pm0.01$\,kpc. The right panel of Figure~\ref{fig:cmd} shows the membership colour-magnitude diagram for NGC\,6709 in the absolute plane. 

The homogeneous catalogue of \citet{2020A&A...640A...1C} gives age of 191 Myr, \(E(B-V)=0.23\) mag, \((m-M)_0=10.09\) mag, and $d=1.041$ kpc.  \citet{2023A&A...673A.119C} adopted a solar-PARSEC composition \(Z=0.013\), \(E(B-V)=0.29\) mag, and a nominal age of 150 Myr, but noted that a 200 Myr track reproduces the \textit{Gaia} turn-off slightly better. Spectroscopy is consistent with a near-solar composition, although the often quoted \([\mathrm{Fe/H}]=-0.01\) dex is a single-star Fe~I abundance rather than a high-precision cluster mean \citep{2018A&A...616A.112S}. Therefore, we overlaid PARSEC isochrone of age 200 Myr (blue) with solar metallicity on the CMD. The error in the distance modulus is shown with blue shaded region on the isochrone and the dotted blue line represents the equal-mass binary sequence.  

Of the 8 cluster members out of 78 variables in NGC\,6709, 7 are classified as rotational variables. The rotational members occupy the young main-sequence locus, with two lying near the photometric binary sequence. Star 1444 is identified as a $\delta$ Scuti candidate in the upper main-sequence, above the equal-mass binary sequence, indicating a binary origin, and is marked by a triangle in Figure~\ref{fig:cmd}. Two rotational variables (IDs 3569 and 2561) also lie close to the equal-mass binary sequence in the CMD, hinting at a binary origin. However, their light curves show no eclipsing or ellipsoidal signatures, so their periodic variability is more likely attributable to rotational modulation than to binarity itself. This member variable distribution is consistent with the young age of NGC\,6709 and provides an observational view of its variability content in the present dataset.
\section{Spectroscopic Analysis and Consistency of Classification through H-R Diagram}\label{spec_ana}
To independently assess the physical plausibility of the variability classes assigned by the random-forest classifier, we examined the positions of the confirmed member variable stars in the $\log(L/L_{\odot})$ versus $\log(T_{\rm eff})$ Hertzsprung–Russell (H–R) diagram. The positions of the pulsating variable stars in this diagram provide an independent consistency check on the classifications obtained from the machine-learning analysis. However, agreement with the H-R diagram instability regions does not uniquely establish a variability type, particularly because different classes may occupy overlapping regions and the inferred stellar parameters are subject to observational uncertainties. We, therefore, interpret the H–R diagram positions as supporting evidence rather than definitive confirmation of the assigned classifications. We estimated effective temperatures, $T_{\rm eff}$, of the variable stars from spectroscopic analysis wherever spectra were available. For the remaining stars, $\log(T_{\rm eff})$ was derived from photometric colours following the empirical relations provided by \citet{2010AJ....140.1158T}.

%

\begin{table*}
\caption{Physical parameters of the variable stars derived from the spectroscopic analysis. The columns list the stellar ID, membership status, equatorial coordinates (RA and Dec), effective temperature (\(T_{\rm eff}\)), surface gravity (\(\log g\)), projected rotational velocity (\(v\sin i\)), radial velocity (RV), variability class assigned by the random-forest classifier, and variability class consistency with the location of the star in the H--R diagram. "Consistent" indicates that the star lies within the expected region for the assigned variability class, and "Marginal" indicates that the star lies close to the boundary of the expected region or is consistent with it within the uncertainties. "N/A" is used for non-member stars that are not included in the H-R diagram as well as for eclipsing binaries, because they do not have any particular defined region on the H-R diagram. Last column gives the variability classification reported in previous studies}.
\setlength{\tabcolsep}{4 pt}
\tablewidth{0pt}
\tabletypesize{\normalsize}
\begin{center}
\begin{tabular}{ccccccccccc}
\hline
\noalign{\smallskip}
ID& Mem.&     RA      &     DEC      & \teff~~ & \logg~~ & \vsini~~ &  RV& Class & Consistency & Literature\\ 
  &           & (deg)       &  (deg)       &   (K)   & (dex)   & (\kms)~~ & (\kms)~~&~~& & classification\\  
\noalign{\smallskip}
\hline

\multicolumn{10}{c}{\dots} \\
\multicolumn{10}{c}{\textbf{NGC 2506}} \\
\multicolumn{10}{c}{\dots} \\

\noalign{\smallskip}
 119& M& 119.957013& -10.776494&  6473$\pm$87& 4.5$\pm$0.3& 118$\pm$10&  79$\pm$1& GDOR& Marginal & GDOR$^{1}$ \\
 134& M& 120.030596& -10.770522&  6526$\pm$80& 2.3$\pm$0.7&   63$\pm$8& 170$\pm$2& AMB& N/A & DSCT/GDOR/SXPHE$^{2}$ \\ 
 154& M& 119.973471& -10.763325&  7225$\pm$40& 4.3$\pm$0.1&   42$\pm$5&  71$\pm$1& DSCT& Consistent & DSCT/HADS$^{1}$ \\
 230& M& 120.003446& -10.729672& 7125$\pm$120& 4.9$\pm$0.4&  61$\pm$10&  83$\pm$5& GDOR& Consistent & GDOR$^{1}$ \\
 445& M& 120.021942& -10.858000&  6624$\pm$77& 4.3$\pm$0.3& 175$\pm$16&  76$\pm$2& GDOR& Consistent & GDOR$^{1}$\\
 479& M& 119.979958& -10.847094&  7075$\pm$60& 4.4$\pm$0.2&  93$\pm$18&  28$\pm$3& GDOR& Consistent & - \\
 527& M& 119.979950& -10.833339& 6498$\pm$117& 2.4$\pm$0.5& 90$\pm$11& 116$\pm$15& GDOR& Consistent & -  \\
 604& M& 119.982296& -10.811522&  6663$\pm$34& 4.5$\pm$0.1&  78$\pm$14& 102$\pm$1& GDOR& Consistent & GDOR$^{1}$  \\
 616& F& 120.039233& -10.809208&  6290$\pm$67& 2.9$\pm$0.4&   14$\pm$2& 128$\pm$1& GDOR& N/A & - \\
 750& M& 119.972608& -10.786781&  7254$\pm$58& 4.3$\pm$0.5&   36$\pm$9&  83$\pm$3& DSCT& Consistent & DSCT$^{1}$ \\
 869& M& 119.990408& -10.769233&  6852$\pm$53& 3.9$\pm$0.1& 108$\pm$14&  93$\pm$1& GDOR& Consistent & GDOR$^{1}$ \\
 986& M& 120.021858& -10.752769&  6895$\pm$76& 4.6$\pm$0.1& 148$\pm$20&  98$\pm$1& GDOR& Consistent & DSCT/GDOR/SXPHE$^{2,3}$ \\
1118& M& 120.022371& -10.727436&  6689$\pm$68& 3.3$\pm$1.1& 103$\pm$14&  99$\pm$2& EB& N/A & EB$^{1,2}$  \\
1129& M& 120.030946& -10.725839&  6903$\pm$75& 4.4$\pm$0.1&  83$\pm$19& 135$\pm$1& GDOR& Consistent & GDOR$^{1}$   \\
1192& M& 119.990308& -10.715117&  6768$\pm$94& 4.4$\pm$0.1&  83$\pm$27&  80$\pm$1& GDOR& Consistent & GDOR$^{1}$ \\
1234& F& 120.042325& -10.707103& 6237$\pm$110& 3.3$\pm$0.5&    6$\pm$5& 142$\pm$1& GDOR& N/A & - \\
1336& M& 120.043150& -10.678303&  6779$\pm$72& 4.4$\pm$0.2&  78$\pm$13&  39$\pm$1& GDOR& Consistent & GDOR$^{1}$ \\
1659& M& 120.055429& -10.830161&  6655$\pm$71& 3.2$\pm$0.8&   36$\pm$6& 218$\pm$1& GDOR& Consistent & GDOR$^{1}$  \\
1691& M& 120.010267& -10.808606& 6946$\pm$114& 4.6$\pm$0.4&  82$\pm$20& 79$\pm$3& GDOR& Consistent & - \\ 
1880& M& 120.019354& -10.811797&  7128$\pm$65& 4.9$\pm$0.3&  61$\pm$13& 86$\pm$1& GDOR& Consistent & GDOR$^{1}$ \\
1948& M& 119.989617& -10.816106&  7143$\pm$56& 4.8$\pm$0.2&  39$\pm$10& 85$\pm$1& GDOR& Consistent & DSCT/GDOR/SXPHE$^{2,3}$\\

\multicolumn{10}{c}{\dots} \\

\multicolumn{10}{c}{\textbf{NGC 6709}} \\

\multicolumn{10}{c}{\dots} \\

944& F& 282.829917& 10.230889& 5996$\pm$134& 3.0$\pm$0.6&   8$\pm$3& -36.6$\pm$0.5& ROT& N/A & -\\
1437& F& 282.749083& 10.264278& 7001$\pm$159& 2.5$\pm$0.3&  59$\pm$7& -14.1$\pm$0.4& GDOR& N/A & VAR$^{3}$ \\
1600& F& 282.893583& 10.278556& 6032$\pm$182& 2.5$\pm$0.5&  11$\pm$4&  33.4$\pm$0.4& ROT& N/A & - \\
1706& F& 282.901292& 10.285667& 6062$\pm$151& 2.0$\pm$0.4&  16$\pm$2& -32.2$\pm$0.5& ROT& N/A & - \\
2161& F& 282.860500& 10.315611& 6047$\pm$101& 3.4$\pm$0.2&  27$\pm$4&  5.8$\pm$0.8& ROT& N/A & - \\
2248& F& 282.841875& 10.321139& 6472$\pm$253& 4.2$\pm$0.3&  10$\pm$2& -18.0$\pm$0.2& UNKNOWN& N/A & - \\
2285& M& 282.910583& 10.323972& 5537$\pm$140& 4.3$\pm$0.5&   7$\pm$4& -9.2$\pm$0.2& ROT& Consistent & - \\
2862& M& 282.834708& 10.364667& 5420$\pm$110& 4.8$\pm$0.4&  10$\pm$3& -9.0$\pm$0.4& ROT& Consistent & ROT$^{4}$ \\
3803& M& 282.856750& 10.427778& 5763$\pm$150& 4.4$\pm$0.4&  12$\pm$3& -10.5$\pm$0.5& ROT& Consistent & - \\
3950& F& 282.900833& 10.436944& 6014$\pm$183& 3.3$\pm$0.7&  15$\pm$5& 52.8$\pm$0.4& ROT& N/A & - \\ \\      

\hline
\end{tabular}
\end{center}
\label{Tab:Spec_Param}
\noindent\footnotesize{${^1}$ \citet{2007A&A...465..965A}; ${^2}$ \citet{2024RNAAS...8..110Z}; ${^3}$ \citet{2006SASS...25...47W}; ${^4}$ \citet{2023A&A...673A.119C}}  
\end{table*}

%

We find 31 variable stars across both clusters with good-quality optical spectra available in the \textit{Gaia} ESO archive. The radial velocities (RVs) and atmospheric parameters, including effective temperatures, of these stars were obtained by modeling the observed spectra with the iSpec package \citep{2014A&A...569A.111B,2019MNRAS.486.2075B} as described in our previous studies \citep{2024MNRAS.532.1212M,2025ApJ...989..123M}. The sample includes 21 variables (19 members) in the NGC\,2506 region and 10 variables (three members) in the NGC\,6709 region. Within iSpec, the observed stellar spectra were cross-correlated with an appropriate reference spectrum to construct the cross-correlation function, from which the RV of each star was determined. The iSpec framework also provides access to several model atmosphere grids and radiative-transfer codes, enabling the construction of synthetic spectra for subsequent determination of the stellar atmospheric parameters. For the spectral synthesis, we employed the SPECTRUM radiative-transfer code \citep{1994AJ....107..742G} together with MARCS stellar atmosphere models \citep{2008A&A...486..951G}, adopting the solar abundance mixture from \citet{2005MSAIS...8...14K}. A grid of synthetic spectra was compared with each observed spectrum, allowing \(T_{\rm eff}\), \(\log g\), and \(v\sin i\) to vary during the fitting procedure. These parameters were optimized simultaneously by minimizing the global \(\chi^2\) between the observed and model spectra. The solution yielding the lowest \(\chi^2\) was adopted to characterize the \(T_{\rm eff}\), \(\log g\), and \(v\sin i\) of each star.

The spectroscopically obtained physical parameters of these 31 variable stars are listed in Table~\ref{Tab:Spec_Param}. The spectroscopically derived effective temperatures show distinct distributions among the different variability classes. The \(\delta\) Sct variables in NGC\,2506 are relatively hot, with \(T_{\rm eff}=7225\pm40\) K and \(7254\pm58\) K for star IDs 154 and 750, respectively. The \(\gamma\) Dor variables span a somewhat broader and generally cooler temperature range. Among the cluster members, their temperatures range from \(6473\pm87\) K to \(7143\pm56\) K. This temperature distribution is broadly consistent with the expected location of \(\gamma\) Dor stars at cooler temperatures and partially overlaps with the \(\delta\) Sct instability strip. The member rotational variables in NGC\,6709 are considerably cooler with \(T_{\rm eff}=5420\)--5763 K, and occupy the lower main sequence in the H-R diagram. In general, all of the rotational variables with spectroscopic measurements have \(T_{\rm eff}\lesssim6100\) K, irrespective of their membership class (M or F; Section~\ref{sec:membership}).

The remaining 29 member variable stars in NGC\,2506 and five in NGC\,6709 do not have spectroscopically determined effective temperatures. Their \(T_{\rm eff}\) values were estimated from the intrinsic \((B-V)_0\) colours using the empirical relations of \citet{1996ApJ...469..355F}, with the corrected polynomial coefficients provided by \citet{2010AJ....140.1158T}. The \(B\) and \(V\) magnitudes for the stars were obtained by transforming the \textit{Gaia} magnitudes to the Johnson \(B\) and \(V\) system. The \(V\)-band magnitudes were derived using the \(G-V\) versus \(G_{\rm BP}-G_{\rm RP}\) transformation provided in the \textit{Gaia} EDR3 documentation \citep{2021A&A...649A...1G}, while the \(B\)-band magnitudes were obtained using the \textit{Gaia} to Johnson transformation of \citet{2025RASTI...4...37R}. The resulting \(B-V\) colours were corrected for the adopted cluster reddening to obtain the intrinsic \((B-V)_0\) colours.

The stellar luminosities, \(\log(L/L_{\odot})\), were estimated following the procedure described in \citet{2023AJ....165...90M}. We calculated the bolometric magnitude as \(M_{\rm bol}=M_V+BC_V\), where we derived \(M_V\) from the adopted cluster distance and extinction. The bolometric correction \(BC_V\) was determined from \(\log(T_{\rm eff})\) using the empirical relations of \citet{2010AJ....140.1158T}. The luminosity was then calculated from \(M_{\rm bol}\) adopting the solar bolometric magnitude \(M_{{\rm bol},\odot}=4.74\) mag \citep{2016AJ....152...41P}. 

\begin{figure*}[htb!]
\includegraphics[width=0.98\textwidth]{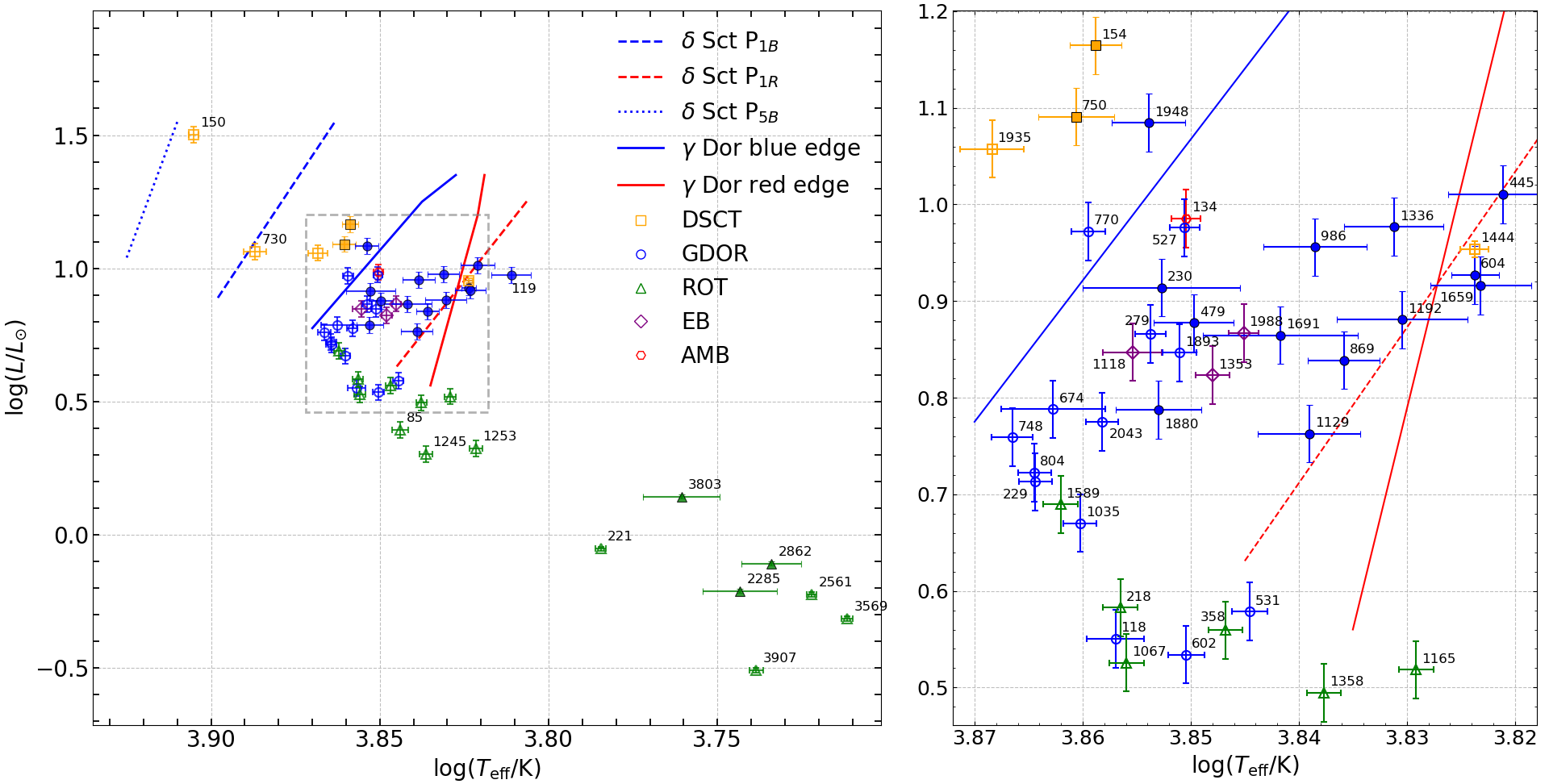}
\caption{Combined H–R diagram of the member variable stars in NGC\,2506 and NGC\,6709. The left panel shows the complete H-R diagram, while the right panel provides an enlarged view of the region indicated by the gray rectangle in the left panel. Open and filled symbols represent stars with photometrically and spectroscopically determined effective temperatures, respectively. The blue and red edges of the theoretical \(\delta\) Sct and \(\gamma\) Dor instability strips are adopted from \citet{2005A&A...435..927D}. P\(_{1B}\) and P\(_{1R}\) indicate the blue and red edges of the fundamental radial mode of the \(\delta\) Sct instability strip. P\(_{5B}\) represents the blue edge of the fourth radial overtone pulsation mode of the \(\delta\) Sct instability strip. The horizontal error bars represent uncertainties in $\log(T_{\rm eff})$ while the vertical error bars show the uncertainty in the $\log(L/L_{\odot})$ values.}
\label{fig:hrd}
\end{figure*}

The classified pulsating variables show a clear correspondence with their expected locations in the H–R diagram as visible in Figure~\ref{fig:hrd}. The corresponding uncertainties in the stellar parameters are also displayed in the diagram. For stars with spectroscopic observations, the uncertainties in \(\log(T_{\rm eff})\) were calculated from the corresponding spectroscopic temperature uncertainties. For stars without spectroscopic measurements, the uncertainties were obtained by propagating the \textit{Gaia} photometric errors through the transformations to intrinsic \((B-V)_0\) colours and the adopted colour–temperature relation. The uncertainties in \(\log(L/L_{\odot})\) arise from the uncertainties in the adopted cluster distance moduli.

%
%

We have shown the blue and red edges of the fundamental radial mode (P\(_{1B}\) and P\(_{1R}\)) of the \(\delta\) Sct instability strip. The \(\delta\) Sct members with IDs 154, 730, 750, and 1935 in NGC\,2506 have a perfect classification confidence score of 1.0 and occupy the hotter and generally more luminous part of the fundamental radial mode of the \(\delta\) Sct instability strip, consistent with the expected location of this class. The \(\delta\) Sct member star 150 in NGC\,2506 is located beyond the fundamental radial mode instability region and closer to the blue edge of the fourth radial overtone (P\(_{5B}\)) region of the \(\delta\) Sct instability strip \citep[see,][]{2005A&A...435..927D}. This location suggests that star 150 may be pulsating in the fourth-order radial overtone mode, although further diagnostics are required to confirm this nature. The member \(\delta\) Sct star 1444 of NGC\,6709 has a moderate classification confidence score of 0.75 and is located closer to the intersection of the red edges of the \(\delta\) Sct and \(\gamma\) Dor instability strips. The location of this \(\delta\) Sct variable on the H-R diagram can also be considered consistent owing to its proximity to the \(\delta\) Sct red edge and uncertainty in the estimation of its \(\log(L/L_{\odot})\) and \(\log(T_{\rm eff})\) values. 

The majority of the \(\gamma\) Dor variables are concentrated at cooler temperatures and lower luminosities than the \(\delta\) Sct stars, with most of them lying within or close to the adopted \(\gamma\) Dor instability region. The \(\gamma\) Dor variable star 119 in NGC\,2506 has low classification confidence of 0.58 and lies slightly outside the \(\gamma\) Dor instability strip. Thus, its classification by the random-forest classifier is only marginally supported by its position on the H–R diagram. However, this member star, identified as V19 by \citet{2007A&A...465..965A}, was also previously classified as a \(\gamma\) Dor variable with a period in close agreement with our estimate, which provides strong support for its classification. The member \(\gamma\) Dor variables 118, 531, 602, and 1035 of NGC\,2506 have classification confidence scores of $\leq$0.65 and lie near or slightly outside the boundaries of the corresponding instability strip. Considering their proximity to the instability strip edges and uncertainty in their \(\log(L/L_{\odot})\) and \(\log(T_{\rm eff})\) values, their classification as \(\gamma\) Dor variables can be considered marginal. This agreement between the relatively low classification confidence scores and their positions in the H–R diagram provides independent support for the ability of our random-forest classifier to assign meaningful confidence scores to variability classifications.

The rotational variables are predominantly located along the cooler and lower main sequence in the H-R diagram. Such a distribution is expected because cooler late-type stars possess convective envelopes that sustain magnetic dynamos, resulting in surface magnetic activity and starspots \citep{2005LRSP....2....8B,2012LRSP....9....1R,2014ApJS..211...24M}. Therefore, we assigned "consistent" status for the member rotational variables in Table~\ref{Tab:Spec_Param} based on the random-forest classifier's classification and their location on the H-R diagram. The eclipsing binary stars occupy a broader region and overlap with the pulsating star populations, as expected because an eclipsing binary classification is determined primarily by the binary geometry rather than by a restricted region of the H–R diagram. 

Overall, the distribution of the variables in the H–R diagram is quite consistent with the variability classes assigned by the random-forest classifier, particularly the systematic separation between the hotter \(\delta\) Sct stars and the generally cooler \(\gamma\) Dor and rotational variables. The H–R diagram was not used as an input to the random-forest classifier; therefore, this examination provides an independent astrophysical consistency check of the classifications.
\section{Discussion}\label{sec:disc}
NGC\,2506 was observed on 30 nights spread over approximately 1028 days, yielding about 10\,722 frames, whereas NGC\,6709 was observed on 12 nights spread over approximately 584 days, yielding 2993 frames. NGC\,2506 was observed on more than twice as many nights, spread over a baseline nearly twice as long, resulting in better phase coverage and more cycles for coherent period recovery in comparison of NGC\,6709. This sparser coverage, together with the stronger crowding and field contamination, is a likely contributor to the higher fraction of variables returned as UNKNOWN in NGC\,6709 (17 of 78, against 7 of 64 in NGC\,2506). Most recovered periods in both fields are shorter than 1 day (41 of 64 in NGC\,2506, 44 of 78 in NGC\,6709). However, night-limited sampling biases the observed period distribution and reduces sensitivity to periods longer than a few days. Additional observations over a longer baseline would mitigate one-day aliasing and extend the sensitivity to longer periods.

The contamination by foreground and background stars is correspondingly higher in NGC\,6709, which is directly reflected in the membership results. Cluster members account for 75\% of detected variables in NGC\,2506 (48 of 64), compared with roughly 10\% in NGC 6709 (8 of 78). The cluster locus is also markedly broader in NGC\,6709, with a fitted intrinsic proper motion dispersion of $\sigma \approx 0.155$ mas yr$^{-1}$ against $\sigma \approx 0.091$ mas yr$^{-1}$ for NGC\,2506, and cluster stars make up only 4\% of the NGC 6709 field compared with 56\% in NGC\,2506. Although the astrometric pipeline recovers a coherent cluster sequence in both fields, NGC\,6709 is found to be intrinsically far more challenging for determining individual star membership.

NGC\,2506 has been used in this work as the primary external validation benchmark, since a previously published catalogue of variables exists for it. Of the 64 variables detected in NGC\,2506, 19 of the detected variables are cross-matched against \citet{2007A&A...465..965A}, including 18 with known periods. Our estimated periods agree with theirs to better than 1.5\%, providing the main external validation of the pipeline. The remaining 45 variables in NGC\,2506 do not appear in \citet{2007A&A...465..965A}. To identify previously reported periods across both clusters, all detected variables were cross-matched by \textit{Gaia} DR3 source identifier and position, with the \textit{Gaia} DR3 variability catalogue \citep{2023A&A...674A..13E}, the ZTF catalogue of periodic variables \citep{2020ApJS..249...18C}, the AAVSO International Variable Star Index (VSX) \citep{2006SASS...25...47W}, and earlier studies of the two clusters \citep{2007A&A...465..965A,2021csss.confE.175C}. In NGC 2506, 40 of the 64 variables, including 29 of the 48 cluster members, have no previously reported periodicity. Among the 24 variables from the NGC\,2506 catalogue known in the literature, 21 show good agreement with the published periods, one has a period approximately half the literature value, and only two differ from the reported periods.

Among the 78 variables identified in NGC\,6709, 69 have no previously reported periods, while nine periodic variables have been known in earlier studies, five of them as cluster members \citep{2020ApJS..249...18C,2023A&A...674A..13E,2023A&A...673A.119C}. We compared these nine variables from the NGC\,6709 catalogue, with the corresponding values available in the literature. Among them, five show good agreement with the literature, two are long-period variables whose periods lie beyond the sensitivity of the present dataset, one had an aliasing effect in the published catalogue, and only one shows a discrepant period in our analysis. Overall, the two clusters demonstrate that the pipeline operates consistently across two markedly distinct observational regimes. The variability analysis of NGC\,2506 establishes the pipeline's external accuracy, while NGC\,6709 demonstrates its generalization to a crowded, heavily contaminated field.

The spectroscopically determined effective temperatures provide an independent consistency check on the variability classes assigned by the random-forest classifier. The \(\delta\) Sct variables are relatively hot (\(T_{\rm eff}\sim7200\) K), while the \(\gamma\) Dor variables generally span \(T_{\rm eff}\sim6200\)--7100 K, consistent with their expected cooler temperature domain and its overlap with the \(\delta\) Sct regime. In contrast, all rotational variables with spectroscopic measurements are cooler (\(T_{\rm eff}\lesssim6100\) K), consistent with rotational modulation arising in cool and magnetically active late-type stars. The locations of the cluster member variables in the H-R diagram further support the physical plausibility of the random-forest classifications for most sources. Although field variables were excluded from the cluster H–R diagram, their spectroscopic temperatures broadly follow the expected distributions for their assigned classes.
\section{Summary and Conclusion}\label{sec:summ}
We developed and applied a unified time-domain photometric pipeline for extracting variable stars in the open clusters NGC\,2506 and NGC\,6709, both observed with the 1.3-m DFOT. Combining our $R$-band time-series analysis with \textit{Gaia} DR3 astrometry and archival Gaia-ESO spectroscopy, we conduct a comprehensive variability study of both clusters. Our main results are summarized below.
\begin{enumerate}
\item From differential light curves of 2102 stars in NGC\,2506 and 4441 stars in NGC\,6709, we identify 64 and 78 periodic variables, with periods of 0.06--11.1\,d and 0.07--11.6\,d, respectively.
 
\item From a maximum-likelihood mixture model of \textit{Gaia} DR3 proper motions and parallaxes, we identify 1173 members of NGC\,2506 and 169 members of NGC\,6709, at distances of $3.20\pm0.11$ and $1.05\pm0.01$\,kpc, respectively. Among the variables, 48 of 64 in NGC\,2506 and 8 of 78 in NGC\,6709 are cluster members.
 
\item Periods are reported here for the first time for 40 variables in NGC\,2506 (29 of them members) and 69 variables in NGC\,6709 (five of them are members).
 
\item The period recovery is validated in NGC\,2506, where we recover 19 of the 28 variables of \citet{2007A&A...465..965A}. For the 18 of these with published periods, our periods agree to better than 1.5\%. The remaining nine are not recovered securely, owing to insufficient phase coverage, low amplitudes, or ambiguous periodograms.
 
\item A random-forest classifier trained on external survey labels reaches a cross-validated accuracy of 0.988 on its training set. It assigns the literature types to all 18 previously classified variables in NGC\,2506 that have published periods. 

\item The member variables of NGC\,2506 comprise 5 $\delta$\,Sct stars, 27 $\gamma$\,Dor stars, 9 rotational variables, 1 eclipsing binary, 1 ambiguous, and 5 unclassified stars. The members of NGC\,6709 comprise 7 rotational variables and one $\delta$\,Sct candidate.
 
\item Spectroscopic effective temperatures order the classes as expected: the two member $\delta$\,Sct stars with spectra lie at $\sim$7200\,K, the member $\gamma$\,Dor stars at 6470--7140\,K, and the rotational variables below $\sim$6100\,K. Of the 20 member variables with spectra that are not eclipsing binaries, 19 lie in the H--R diagram region expected for their assigned class.
 
\item The classifications are most secure for the $\delta$\,Sct and $\gamma$\,Dor members of NGC\,2506, for which external and spectroscopic checks are available. The classifications of the rotational variables, and of the field variables in NGC\,6709, should be regarded as provisional. Multi-band, higher-cadence photometry and time-resolved spectroscopy are needed to confirm these types.
\end{enumerate}
%
\begin{acknowledgments}
JM acknowledges support from the Natural Science Foundation of Xinjiang Uygur Autonomous Region (grant 2024D01B89) and the Tianchi Talent project. PKN acknowledges support from the Centro de Astrofisica y Tecnologias Afines (CATA) fellowship via grant Agencia Nacional de Investigacion y Desarrollo (ANID), BASAL FB210003. YZ acknowledges support from the Central Government Guidance Fund for Local Sci-Tech Development (No. ZYYD2025QY27) and the Chinese Academy of Sciences (CAS) "Light of West China" Program (No. 2022-XBQNXZ-013). This work has made use of data from the European Space Agency (ESA) mission \textit{Gaia} (https://www.cosmos.esa.int/Gaia), processed by the \textit{Gaia} Data Processing and Analysis Consortium (DPAC, https://www.cosmos.esa.int/web/GAIA/dpac/consortium).
\end{acknowledgments}

\begin{contribution}
YCJ acquired the photometric data, performed the data reduction, conceptualized the study, and contributed to manuscript editing. RRB carried out the formal data analysis, constructed and validated the pipeline, and contributed to manuscript editing. JM performed the spectroscopic analysis of the variable stars and validated their classifications. PKN contributed to manuscript editing. AS performed the initial analysis of the photometric data. YZ has been part of the discussion throughout the preparation of the draft.




\end{contribution}

%
\facilities{Gaia, DFOT:1.3m}


\bibliography{main}{}
\bibliographystyle{aasjournalv7}


\appendix


\section{confusion matrix of the random-forest classifier}
\begin{table}[!h]
\caption{Cross-validated confusion matrix of the random-forest classifier on the training set. Rows are the catalogue (true) class, columns the predicted class; the diagonal, set in bold, holds the correctly classified stars. Every prediction is out-of-fold, so no star is scored by a forest that saw it during training. The final column gives the number of training stars in each class. Of the 21\,666 stars, 21\,409 are recovered in their catalogue class while 257 are not, which yields an overall accuracy of 0.9881.}
\label{tab:confusion_matrix}
\centering
\small
\begin{tabular}{lrrrrrrrrrr}
\toprule
 & \multicolumn{9}{c}{Predicted class} & \\
\cmidrule(lr){2-10}
True class & RRLYR & DSCT & GDOR & CEP & EB & MIRA & SRV & ROT & RS & $N$ \\
\midrule
RRLYR & 2500 & $\cdot$ & $\cdot$ & $\cdot$ & $\cdot$ & $\cdot$ & $\cdot$ & $\cdot$ & $\cdot$ & 2500 \\
DSCT & $\cdot$ & 2486 & 14 & $\cdot$ & $\cdot$ & $\cdot$ & $\cdot$ & $\cdot$ & $\cdot$ & 2500 \\
GDOR & 1 & 31 & 2459 & $\cdot$ & 1 & $\cdot$ & $\cdot$ & 7 & 1 & 2500 \\
CEP & $\cdot$ & $\cdot$ & 6 & 1648 & $\cdot$ & 1 & 8 & 4 & 16 & 1683 \\
EB & $\cdot$ & $\cdot$ & 6 & 1 & 2475 & 1 & 2 & 8 & 7 & 2500 \\
MIRA & $\cdot$ & $\cdot$ & $\cdot$ & $\cdot$ & $\cdot$ & 2486 & 14 & $\cdot$ & $\cdot$ & 2500 \\
SRV & $\cdot$ & $\cdot$ & $\cdot$ & 3 & 4 & 26 & 2452 & $\cdot$ & $\cdot$ & 2485 \\
ROT & $\cdot$ & $\cdot$ & 14 & $\cdot$ & 7 & $\cdot$ & $\cdot$ & 2442 & 37 & 2500 \\
RS & $\cdot$ & $\cdot$ & 4 & 17 & 7 & $\cdot$ & $\cdot$ & 9 & 2461 & 2498 \\
\bottomrule
\end{tabular}
\end{table}
\begin{table}
\caption{Per-class precision, recall and $F_1$ score of the random-forest classifier, computed from the out-of-fold predictions of Table~\ref{tab:confusion_matrix}. $N$ is the number of training stars in the class. Recall is the quantity quoted per class in the text; it is unity for RR~Lyrae, whose precision is nevertheless finite because one $\gamma$~Doradus star is predicted as an RR~Lyrae.
}
\label{tab:classifier_metrics}
\centering
\begin{tabular}{lrrrr}
\toprule
Class & Precision & Recall & $F_1$ & $N$ \\
\midrule
RRLYR & 0.9996 & 1.0000 & 0.9998 & 2500 \\
DSCT & 0.9877 & 0.9944 & 0.9910 & 2500 \\
GDOR & 0.9824 & 0.9836 & 0.9830 & 2500 \\
CEP & 0.9874 & 0.9792 & 0.9833 & 1683 \\
EB & 0.9924 & 0.9900 & 0.9912 & 2500 \\
MIRA & 0.9889 & 0.9944 & 0.9916 & 2500 \\
SRV & 0.9903 & 0.9867 & 0.9885 & 2485 \\
ROT & 0.9887 & 0.9768 & 0.9827 & 2500 \\
RS & 0.9758 & 0.9852 & 0.9805 & 2498 \\
\midrule
Macro average & 0.9881 & 0.9878 & 0.9880 & 21666 \\
\bottomrule
\end{tabular}
\end{table}

%
%


\end{document}